\pdfoutput=1
\documentclass[preprint,3p,10pt]{elsarticle}
\usepackage[utf8]{inputenc}
\usepackage[T1]{fontenc}
\usepackage{lmodern}
\usepackage{amsmath,amssymb}
\usepackage{booktabs}
\usepackage{graphicx}
\usepackage{xcolor}
\usepackage[safe]{tipa}
\usepackage{multirow}
\usepackage{enumitem}
\usepackage{microtype}
\usepackage{adjustbox}
\usepackage{float}
\usepackage{xspace}
\usepackage{url}
\usepackage[hidelinks]{hyperref}
\usepackage{orcidlink}
\DeclareRobustCommand{\orcid}[1]{\,\orcidlink{#1}}
\makeatletter
\gdef\emailauthor#1#2{\stepcounter{ead}%
     \g@addto@macro\@elseads{\raggedright%
      \let\corref\@gobble\let\orcid\@gobble\def\@@tmp{#1}%
      \eadsep{\ttfamily\expandafter\strip@prefix\meaning\@@tmp}
      (#2)\def\eadsep{\unskip,\space}}%
}
\makeatother
\usepackage[capitalise,noabbrev]{cleveref}
\crefformat{appendix}{#2#1#3}\Crefformat{appendix}{#2#1#3}
\hypersetup{colorlinks=true, linkcolor=[rgb]{0.1,0.25,0.6}, citecolor=[rgb]{0.1,0.25,0.6}, urlcolor=[rgb]{0.1,0.25,0.6}}
\setlist{itemsep=2pt, topsep=3pt}
\xspaceaddexceptions{\%}

\makeatletter\newcommand{\rawinput}{\@@input}\makeatother
\newcommand{\R}[1]{\ifcsname R@#1\endcsname\csname R@#1\endcsname\else\textbf{??}\typeout{MISSING-NUMBER: #1}\fi}
\expandafter\def\csname R@ab:chunk:retries\endcsname{0}
\expandafter\def\csname R@ab:full:cs:c1\endcsname{94\%}
\expandafter\def\csname R@ab:full:egy_digits:err\endcsname{0.073}
\expandafter\def\csname R@ab:full:egy_main:err\endcsname{0.030}
\expandafter\def\csname R@ab:no_normaliser:egy_digits:err\endcsname{0.072}
\expandafter\def\csname R@ab:no_transcript:cs:c1\endcsname{61\%}
\expandafter\def\csname R@ab:no_transcript:egy_main:err\endcsname{0.051}
\expandafter\def\csname R@ab:no_transcript:egy_main:sim_ecapa:ci\endcsname{[\ensuremath{-}0.061, \ensuremath{-}0.015]}
\expandafter\def\csname R@ab:no_transcript:egy_main:sim_ecapa:diff\endcsname{\ensuremath{-}0.038}
\expandafter\def\csname R@ab:no_transcript:en:sim_ecapa:diff\endcsname{\ensuremath{-}0.064}
\expandafter\def\csname R@ab:share:notrans:cer\endcsname{55\%}
\expandafter\def\csname R@ab:share:notrans:ecapa\endcsname{67\%}
\expandafter\def\csname R@asr:large:cer\endcsname{0.071}
\expandafter\def\csname R@asr:turbo:cer\endcsname{0.070}
\expandafter\def\csname R@bench:arz:audio\endcsname{9.4}
\expandafter\def\csname R@bench:arz:time\endcsname{6.3}
\expandafter\def\csname R@bench:arz:words\endcsname{23}
\expandafter\def\csname R@bench:arzlong:audio\endcsname{41.1}
\expandafter\def\csname R@bench:arzlong:time\endcsname{27.5}
\expandafter\def\csname R@bench:arzlong:words\endcsname{118}
\expandafter\def\csname R@bench:load\endcsname{33}
\expandafter\def\csname R@bench:voice\endcsname{0.29}
\expandafter\def\csname R@bench:vram\endcsname{8.11}
\expandafter\def\csname R@bk:cb-v2:c1pct\endcsname{17\%}
\expandafter\def\csname R@bk:cb-v2:cer\endcsname{0.056}
\expandafter\def\csname R@bk:cb-v3:c1pct\endcsname{21\%}
\expandafter\def\csname R@bk:cb-v3:cer\endcsname{0.035}
\expandafter\def\csname R@bk:namaa:c1pct\endcsname{93\%}
\expandafter\def\csname R@bk:voxcpm2-prompt:c1pct\endcsname{91\%}
\expandafter\def\csname R@bk:voxcpm2-prompt:ecapa\endcsname{0.769}
\expandafter\def\csname R@bk:voxcpm2:c1pct\endcsname{82\%}
\expandafter\def\csname R@bk:voxcpm2:cer\endcsname{0.065}
\expandafter\def\csname R@bk:voxcpm2:cpurtf\endcsname{31}
\expandafter\def\csname R@bk:voxcpm2:ecapa\endcsname{0.714}
\expandafter\def\csname R@cal:fleurs:cer\endcsname{0.014}
\expandafter\def\csname R@cal:lahgtna:c1pct\endcsname{90\%}
\expandafter\def\csname R@cal:lahgtna:c2pct\endcsname{98\%}
\expandafter\def\csname R@cal:lahgtna:cer\endcsname{0.071}
\expandafter\def\csname R@cal:niletts:cer\endcsname{0.019}
\expandafter\def\csname R@cal:spk:ceiling\endcsname{0.870}
\expandafter\def\csname R@cal:spk:floor\endcsname{0.184}
\expandafter\def\csname R@chunk:maxchars\endcsname{1,000}
\expandafter\def\csname R@cs:arabic:c1pct\endcsname{79\%}
\expandafter\def\csname R@cs:arabic:cer\endcsname{0.093}
\expandafter\def\csname R@cs:keep:c1pct\endcsname{71\%}
\expandafter\def\csname R@cs:keep:cer\endcsname{0.092}
\expandafter\def\csname R@df:ba-ho:jiim\endcsname{96\%}
\expandafter\def\csname R@df:cb-v2:jiim\endcsname{9\%}
\expandafter\def\csname R@df:cb-v2:qaaf\endcsname{0.51}
\expandafter\def\csname R@df:cb-v3:jiim\endcsname{20\%}
\expandafter\def\csname R@df:cb-v3:qaaf\endcsname{0.44}
\expandafter\def\csname R@df:d:voxcpm2-cb-v3:jiim\endcsname{+74}
\expandafter\def\csname R@df:d:voxcpm2-cb-v3:jiim:ci\endcsname{[+49, +92]}
\expandafter\def\csname R@df:fleurs_ar_eg:jiim\endcsname{81\%}
\expandafter\def\csname R@df:fleurs_ar_eg:qaaf\endcsname{0.84}
\expandafter\def\csname R@df:lahgtna:jiim\endcsname{35\%}
\expandafter\def\csname R@df:lahgtna:qaaf\endcsname{0.06}
\expandafter\def\csname R@df:lahgtna_eg:jiim\endcsname{92\%}
\expandafter\def\csname R@df:lahgtna_eg:qaaf\endcsname{0.07}
\expandafter\def\csname R@df:rho:c1\endcsname{+0.75}
\expandafter\def\csname R@df:rho:c2\endcsname{+0.82}
\expandafter\def\csname R@df:rho:cer\endcsname{+0.33}
\expandafter\def\csname R@df:voxcpm2-ho:jiim\endcsname{95\%}
\expandafter\def\csname R@df:voxcpm2:jiim\endcsname{94\%}
\expandafter\def\csname R@df:voxcpm2:qaaf\endcsname{0.09}
\expandafter\def\csname R@fig:offscale\endcsname{lahgtna (ft., CER 0.442) and the diagnostic PyPI loader of Chatterbox V3 (CER 0.230)}
\expandafter\def\csname R@g1:bar\endcsname{54\%}
\expandafter\def\csname R@g3:en:simbar\endcsname{0.699}
\expandafter\def\csname R@g3:fr:simbar\endcsname{0.720}
\expandafter\def\csname R@ho:ba:en:ecapa\endcsname{0.779}
\expandafter\def\csname R@ho:ba:en:fail\endcsname{0 of 42}
\expandafter\def\csname R@ho:ba:en:wer\endcsname{0.003}
\expandafter\def\csname R@ho:ba:fr:ecapa\endcsname{0.792}
\expandafter\def\csname R@ho:ba:fr:wer\endcsname{0.030}
\expandafter\def\csname R@ho:voxcpm2:en:ecapa\endcsname{0.655}
\expandafter\def\csname R@ho:voxcpm2:en:fail\endcsname{2 of 42}
\expandafter\def\csname R@kappa:gen\endcsname{0.46}
\expandafter\def\csname R@kappa:real\endcsname{0.64}
\expandafter\def\csname R@lab:cb-v3:Gulf\endcsname{21\%}
\expandafter\def\csname R@lab:cb-v3:Levantine\endcsname{34\%}
\expandafter\def\csname R@lab:cb-v3:MSA\endcsname{17\%}
\expandafter\def\csname R@lab:chat:lev\endcsname{44\%}
\expandafter\def\csname R@lf:ba:arz:audio_sec\endcsname{71}
\expandafter\def\csname R@lf:ba:arz:chunks\endcsname{1.2}
\expandafter\def\csname R@lf:ba:retries\endcsname{0}
\expandafter\def\csname R@lfp:arz:err:ci\endcsname{[\ensuremath{-}0.036, +0.116]}
\expandafter\def\csname R@lfp:arz:err:diff\endcsname{+0.016}
\expandafter\def\csname R@lfp:arz:sim_ecapa:ci\endcsname{[+0.021, +0.089]}
\expandafter\def\csname R@lfp:arz:sim_ecapa:diff\endcsname{+0.048}
\expandafter\def\csname R@lfp:en:sim_ecapa:ci\endcsname{[+0.085, +0.210]}
\expandafter\def\csname R@lfp:en:sim_ecapa:diff\endcsname{+0.131}
\expandafter\def\csname R@lfp:fr:sim_ecapa:ci\endcsname{[+0.055, +0.102]}
\expandafter\def\csname R@lfp:fr:sim_ecapa:diff\endcsname{+0.077}
\expandafter\def\csname R@lfw:clip:ba:arz02:seq\endcsname{0.491}
\expandafter\def\csname R@lfw:clip:ba:arz02:win\endcsname{0.048}
\expandafter\def\csname R@lfw:clip:ba:arz05:win\endcsname{0.725}
\expandafter\def\csname R@lfw:clip:voxcpm2:arz05:win\endcsname{0.713}
\expandafter\def\csname R@lfwp:arz:err_win:ci\endcsname{[\ensuremath{-}0.050, \ensuremath{-}0.001]}
\expandafter\def\csname R@lfwp:arz:err_win:diff\endcsname{\ensuremath{-}0.017}
\expandafter\def\csname R@mlc:clips\endcsname{204}
\expandafter\def\csname R@mlc:mean:egy:egy1:no\endcsname{2.49}
\expandafter\def\csname R@mlc:mean:egy:egy1:yes\endcsname{3.79}
\expandafter\def\csname R@mlc:perclip\endcsname{2.1}
\expandafter\def\csname R@mlc:rho:egy:cer\endcsname{+0.03}
\expandafter\def\csname R@mlc:rho:egy:cer:ci\endcsname{[\ensuremath{-}0.16, +0.23]}
\expandafter\def\csname R@mlc:rho:egy:p1\endcsname{+0.42}
\expandafter\def\csname R@mlc:rho:egy:p1:ci\endcsname{[+0.22, +0.55]}
\expandafter\def\csname R@mlc:rho:egy:p2\endcsname{+0.41}
\expandafter\def\csname R@mlc:rho:egy:p2:ci\endcsname{[+0.23, +0.54]}
\expandafter\def\csname R@mlc:rhow:egy:p1\endcsname{+0.15}
\expandafter\def\csname R@mlc:rhow:egy:p2\endcsname{+0.25}
\expandafter\def\csname R@mlt:alpha:egy\endcsname{0.53}
\expandafter\def\csname R@mlt:alpha:nat\endcsname{0.43}
\expandafter\def\csname R@mlt:alpha:units\endcsname{179}
\expandafter\def\csname R@mlt:ba:egy\endcsname{3.84}
\expandafter\def\csname R@mlt:ba:nat\endcsname{3.42}
\expandafter\def\csname R@mlt:ba:ww\endcsname{23\%}
\expandafter\def\csname R@mlt:c:ba-cb-v3:egy:est\endcsname{+2.98}
\expandafter\def\csname R@mlt:c:ba-cb-v3:egy:p\endcsname{$p<0.001$}
\expandafter\def\csname R@mlt:c:ba-cb-v3:nat:est\endcsname{+2.60}
\expandafter\def\csname R@mlt:c:ba-voxcpm2:egy:ci\endcsname{[\ensuremath{-}0.63, +0.42]}
\expandafter\def\csname R@mlt:c:ba-voxcpm2:egy:est\endcsname{\ensuremath{-}0.11}
\expandafter\def\csname R@mlt:c:ba-voxcpm2:egy:p\endcsname{$p=0.69$}
\expandafter\def\csname R@mlt:c:ba-voxcpm2:nat:ci\endcsname{[\ensuremath{-}0.99, +0.06]}
\expandafter\def\csname R@mlt:c:ba-voxcpm2:nat:est\endcsname{\ensuremath{-}0.46}
\expandafter\def\csname R@mlt:c:ba-voxcpm2:nat:p\endcsname{$p=0.16$}
\expandafter\def\csname R@mlt:c:voxcpm2-cb-v3:egy:ci\endcsname{[+2.47, +3.69]}
\expandafter\def\csname R@mlt:c:voxcpm2-cb-v3:egy:est\endcsname{+3.08}
\expandafter\def\csname R@mlt:c:voxcpm2-cb-v3:egy:p\endcsname{$p<0.001$}
\expandafter\def\csname R@mlt:c:voxcpm2-cb-v3:nat:ci\endcsname{[+2.45, +3.68]}
\expandafter\def\csname R@mlt:c:voxcpm2-cb-v3:nat:est\endcsname{+3.06}
\expandafter\def\csname R@mlt:cb-v3:egy\endcsname{1.96}
\expandafter\def\csname R@mlt:cb-v3:nat\endcsname{1.92}
\expandafter\def\csname R@mlt:cb-v3:ww\endcsname{60\%}
\expandafter\def\csname R@mlt:complete\endcsname{20}
\expandafter\def\csname R@mlt:dev:headphones_or_earbuds:cb-v3:egy\endcsname{1.89}
\expandafter\def\csname R@mlt:dev:headphones_or_earbuds:voxcpm2:egy\endcsname{3.93}
\expandafter\def\csname R@mlt:dev:loudspeaker:cb-v3:egy\endcsname{2.04}
\expandafter\def\csname R@mlt:dev:loudspeaker:voxcpm2:egy\endcsname{3.74}
\expandafter\def\csname R@mlt:dev:phones\endcsname{9}
\expandafter\def\csname R@mlt:dev:speaker\endcsname{9}
\expandafter\def\csname R@mlt:excl\endcsname{2}
\expandafter\def\csname R@mlt:govs\endcsname{6}
\expandafter\def\csname R@mlt:lists\endcsname{9}
\expandafter\def\csname R@mlt:n\endcsname{18}
\expandafter\def\csname R@mlt:real:egy\endcsname{3.76}
\expandafter\def\csname R@mlt:rho:c1\endcsname{+1.0}
\expandafter\def\csname R@mlt:rho:c2\endcsname{+1.0}
\expandafter\def\csname R@mlt:rho:cer\endcsname{+0.4}
\expandafter\def\csname R@mlt:unfinished\endcsname{17}
\expandafter\def\csname R@mlt:voxcpm2:egy\endcsname{3.83}
\expandafter\def\csname R@mlt:voxcpm2:nat\endcsname{3.65}
\expandafter\def\csname R@mlt:voxcpm2:ww\endcsname{30\%}
\expandafter\def\csname R@pt:ba_minus_cb-v3:egy_main:c1:ci\endcsname{[+42, +83]}
\expandafter\def\csname R@pt:ba_minus_cb-v3:egy_main:c1:diff\endcsname{+65 points}
\expandafter\def\csname R@pt:ba_minus_cb-v3:egy_main:cer_best:ci\endcsname{[\ensuremath{-}0.044, +0.004]}
\expandafter\def\csname R@pt:ba_minus_cb-v3:egy_main:cer_best:diff\endcsname{\ensuremath{-}0.017}
\expandafter\def\csname R@pt:ba_minus_cb-v3:egy_main:mos_p808:ci\endcsname{[\ensuremath{-}0.23, \ensuremath{-}0.07]}
\expandafter\def\csname R@pt:ba_minus_cb-v3:egy_main:mos_p808:diff\endcsname{\ensuremath{-}0.15}
\expandafter\def\csname R@pt:ba_minus_voxcpm2:egy_main:c1:ci\endcsname{[\ensuremath{-}3, +19]}
\expandafter\def\csname R@pt:ba_minus_voxcpm2:egy_main:c1:diff\endcsname{+6 points}
\expandafter\def\csname R@pt:ba_minus_voxcpm2:egy_main:cer_best:ci\endcsname{[\ensuremath{-}0.059, \ensuremath{-}0.008]}
\expandafter\def\csname R@pt:ba_minus_voxcpm2:egy_main:cer_best:diff\endcsname{\ensuremath{-}0.031}
\expandafter\def\csname R@pt:ba_minus_voxcpm2:egy_main:cer_best:pholm\endcsname{p_{\mathrm{Holm}}=0.010}
\expandafter\def\csname R@pt:ba_minus_voxcpm2:egy_main:mos_p808:ci\endcsname{[+0.07, +0.26]}
\expandafter\def\csname R@pt:ba_minus_voxcpm2:egy_main:mos_p808:diff\endcsname{+0.17}
\expandafter\def\csname R@pt:ba_minus_voxcpm2:egy_main:sim_ecapa:ci\endcsname{[+0.035, +0.086]}
\expandafter\def\csname R@pt:ba_minus_voxcpm2:egy_main:sim_ecapa:diff\endcsname{+0.058}
\expandafter\def\csname R@pt:ba_minus_voxcpm2:egy_main:sim_ecapa:pholm\endcsname{p_{\mathrm{Holm}}<0.001}
\expandafter\def\csname R@pt:voxcpm2_minus_cb-v3:egy_main:c1:ci\endcsname{[+35, +78]}
\expandafter\def\csname R@pt:voxcpm2_minus_cb-v3:egy_main:c1:diff\endcsname{+58 points}
\expandafter\def\csname R@pt:voxcpm2_minus_cb-v3:egy_main:c1:pholm\endcsname{p_{\mathrm{Holm}}<0.001}
\expandafter\def\csname R@pt:voxcpm2_minus_cb-v3:egy_main:c2:ci\endcsname{[+18, +49]}
\expandafter\def\csname R@pt:voxcpm2_minus_cb-v3:egy_main:c2:diff\endcsname{+33 points}
\expandafter\def\csname R@pt:voxcpm2_minus_cb-v3:egy_main:c2:pholm\endcsname{p_{\mathrm{Holm}}<0.001}
\expandafter\def\csname R@pt:voxcpm2_minus_cb-v3:egy_main:cer_best:ci\endcsname{[\ensuremath{-}0.015, +0.044]}
\expandafter\def\csname R@pt:voxcpm2_minus_cb-v3:egy_main:cer_best:diff\endcsname{+0.014}
\expandafter\def\csname R@pt:voxcpm2_minus_cb-v3:egy_main:mos_p808:ci\endcsname{[\ensuremath{-}0.43, \ensuremath{-}0.22]}
\expandafter\def\csname R@pt:voxcpm2_minus_cb-v3:egy_main:mos_p808:diff\endcsname{\ensuremath{-}0.32}
\expandafter\def\csname R@pt:voxcpm2_minus_cb-v3:egy_main:sim_ecapa:ci\endcsname{[\ensuremath{-}0.029, +0.050]}
\expandafter\def\csname R@pt:voxcpm2_minus_cb-v3:egy_main:sim_ecapa:diff\endcsname{+0.012}
\expandafter\def\csname R@rank:c1c2:p\endcsname{0.004}
\expandafter\def\csname R@rank:c1c2:rho\endcsname{0.85}
\expandafter\def\csname R@ref:cb-v3:egy:c1\endcsname{12\%}
\expandafter\def\csname R@ref:cb-v3:egy:c2\endcsname{62\%}
\expandafter\def\csname R@ref:cb-v3:msa:c1\endcsname{17\%}
\expandafter\def\csname R@ref:cb-v3:msa:c2\endcsname{33\%}
\expandafter\def\csname R@ref:clean:n\endcsname{222}
\expandafter\def\csname R@ref:egy:nvoices\endcsname{2}
\expandafter\def\csname R@ref:msa:nvoices\endcsname{3}
\expandafter\def\csname R@ref:n:egyboth\endcsname{2}
\expandafter\def\csname R@ref:n:msaboth\endcsname{3}
\expandafter\def\csname R@ref:voxcpm2:egy:c1\endcsname{81\%}
\expandafter\def\csname R@ref:voxcpm2:egy:c2\endcsname{84\%}
\expandafter\def\csname R@ref:voxcpm2:msa:c1\endcsname{85\%}
\expandafter\def\csname R@ref:voxcpm2:msa:c2\endcsname{60\%}
\expandafter\def\csname R@s3:ba:egy_digits:cer_best\endcsname{0.080}
\expandafter\def\csname R@s3:ba:egy_main:cer_best\endcsname{0.029}
\expandafter\def\csname R@s3:ba:egy_main:sim_ecapa\endcsname{0.768}
\expandafter\def\csname R@s3:cb-v3:egy_main:c1\endcsname{26\%}
\expandafter\def\csname R@s3:nseeds\endcsname{3}
\expandafter\def\csname R@s3:voxcpm2:egy_digits:cer_best\endcsname{0.136}
\expandafter\def\csname R@s3:voxcpm2:egy_main:c1\endcsname{85\%}
\expandafter\def\csname R@s3:voxcpm2:egy_main:cer_best\endcsname{0.060}
\expandafter\def\csname R@s3:voxcpm2:egy_main:sim_ecapa\endcsname{0.710}
\expandafter\def\csname R@sel3:cer:cbv3\endcsname{84\%}
\expandafter\def\csname R@sel3:dnsmos:cbv3\endcsname{100\%}
\expandafter\def\csname R@sel:B\endcsname{10{,}000}
\expandafter\def\csname R@sel:all:cer:fail1\endcsname{73\%}
\expandafter\def\csname R@sel:bar:c1\endcsname{54\%}
\expandafter\def\csname R@sel:bar:c2\endcsname{59\%}
\expandafter\def\csname R@sel:eligible:amended:pickshare\endcsname{$>$99\%}
\expandafter\def\csname R@sel:eligible:cer:fail1\endcsname{93\%}
\expandafter\def\csname R@sel:eligible:cer:fail2\endcsname{72\%}
\expandafter\def\csname R@sel:eligible:cer:pick\endcsname{Chatterbox V3}
\expandafter\def\csname R@sel:eligible:cer:pickshare\endcsname{89\%}
\expandafter\def\csname R@sel:eligible:dnsmos:fail1\endcsname{$>$99\%}
\expandafter\def\csname R@sel:eligible:dnsmos:fail2\endcsname{77\%}
\expandafter\def\csname R@sel:eligible:ecapa:fail1\endcsname{95\%}
\expandafter\def\csname R@sel:eligible:ecapa:fail2\endcsname{90\%}
\expandafter\def\csname R@sel:rhoc1\endcsname{0.15}
\expandafter\def\csname R@sel:rhoc1:ci\endcsname{[\ensuremath{-}0.62, 0.33]}
\expandafter\def\csname R@sel:rhoc2\endcsname{0.00}
\expandafter\def\csname R@sel:rhoc2:ci\endcsname{[\ensuremath{-}0.57, 0.17]}
\expandafter\def\csname R@wm:att:babble_10dB:det\endcsname{42 of 60}
\expandafter\def\csname R@wm:att:n\endcsname{24}
\expandafter\def\csname R@wm:att:nclean\endcsname{270}
\expandafter\def\csname R@wm:att:nfull\endcsname{11}
\expandafter\def\csname R@wm:att:nreal\endcsname{210}
\expandafter\def\csname R@wm:att:nvox\endcsname{60}
\expandafter\def\csname R@wm:att:nwm\endcsname{60}
\expandafter\def\csname R@wm:att:speed_+5pct:det\endcsname{0 of 60}
\expandafter\def\csname R@wm:att:tempo_+5pct:bits\endcsname{60 of 60}
\expandafter\def\csname R@wm:att:white_10dB:det\endcsname{7 of 60}
\expandafter\def\csname R@wm:fp:bits\endcsname{0}
\expandafter\def\csname R@wm:fp:det\endcsname{0}
\expandafter\def\csname R@wm:fp:hi\endcsname{0.06\%}
\expandafter\def\csname R@wm:fp:n\endcsname{6{,}750}
\expandafter\def\csname R@xl:cross_en:ba\endcsname{0.730}
\expandafter\def\csname R@xl:cross_en:raw\endcsname{0.639}
\expandafter\def\csname R@xl:cross_fr:ba\endcsname{0.696}
\expandafter\def\csname R@xl:cross_fr:raw\endcsname{0.570}

\newcommand{\ar}[1]{\raisebox{-0.55ex}{\includegraphics[height=2.6ex]{generated/ar/#1.pdf}}}

\newcommand{\BA}{BA\xspace}
\newcommand{\vox}{VoxCPM2\xspace}
\newcommand{\cbthree}{Chatterbox~V3\xspace}
\newcommand{\hfmodel}{\url{https://huggingface.co/mahmoudalyosify/BA}}
\newcommand{\hfspace}{\url{https://huggingface.co/spaces/mahmoudalyosify/BA}}
\newcommand{\zenodo}{\href{https://doi.org/10.5281/zenodo.24517174}{doi:10.5281/zenodo.24517174}}
\newcommand{\papertitle}{BA: Right Words, Wrong Dialect.\\ Standard Metrics Pick the Wrong Model\\ for Egyptian Arabic Voice Cloning}
\AtBeginDocument{\hypersetup{pdftitle={BA: Right Words, Wrong Dialect. Standard Metrics Pick the Wrong Model for Egyptian Arabic Voice Cloning}, pdfauthor={Mahmoud Alyosify}}}

\makeatletter   
\def\ps@pprintTitle{\let\@oddhead\@empty\let\@evenhead\@empty\def\@oddfoot{\hfil\thepage\hfil}\let\@evenfoot\@oddfoot}
\makeatother
\begin{document}
\begin{frontmatter}
\title{\papertitle}
\author[a]{Mahmoud Alyosify\orcid{0009-0005-1336-2726}\corref{cor1}}
\ead{mahmoud.alyosify@queensu.ca}
\cortext[cor1]{Corresponding author.}
\affiliation[a]{organization={Queen's University}, city={Kingston}, state={Ontario}, country={Canada}}
\begin{abstract}
Open zero-shot voice-cloning models are chosen on intelligibility (the character error rate, CER, of a speech
recogniser), speaker similarity and predicted quality. For a dialect, none of these measures what listeners notice
first. We evaluated seven open models in nine configurations on colloquial Egyptian Arabic, with every metric
calibrated on real speech and a dialect bar set relative to real colloquial Egyptian. Among the licence-eligible base
models, choosing by lowest CER, highest speaker similarity or highest predicted quality selects a Chatterbox model that
fails the dialect bar in \R{sel:eligible:cer:fail1}, \R{sel:eligible:ecapa:fail1} and \R{sel:eligible:dnsmos:fail1}
of bootstrap resamples over texts and voices. Over three seeds on held-out sentences, \vox and \cbthree cannot be told
apart by CER or speaker similarity, and predicted quality prefers \cbthree, yet a dialect classifier labels
\R{s3:voxcpm2:egy_main:c1} of \vox's outputs Egyptian and \R{s3:cb-v3:egy_main:c1} of \cbthree's; a second classifier,
trained on different data, agrees, and so do \R{mlt:n} native listeners in a blind test (\R{mlt:cb-v3:egy} against
\R{mlt:voxcpm2:egy} on a five-point Egyptian scale). Our own selection rule, committed before any model ran, ranked by CER and chose the
non-Egyptian model; we report its amendment. On \vox we build \BA, an engine that leaves the weights unchanged and adds
Egyptian number normalisation, a loanword policy, automatic reference transcription, reference screening and checked
long-text generation. On held-out sentences \BA lowers CER from \R{s3:voxcpm2:egy_main:cer_best} to
\R{s3:ba:egy_main:cer_best} and raises speaker similarity from \R{s3:voxcpm2:egy_main:sim_ecapa} to
\R{s3:ba:egy_main:sim_ecapa}, matching \cbthree's CER while keeping the dialect. Ablations trace the gain to the
automatic transcript and show that the Egyptian number normaliser is invisible to CER. \BA is released with a consent
step, no storage of uploads and a watermark on every output. It is named after the ancient Egyptian \emph{ba}, the part
of the soul that carries a person's individuality.

\end{abstract}
\begin{keyword}
voice cloning \sep zero-shot text-to-speech \sep Egyptian Arabic \sep dialect identification \sep
evaluation \sep audio watermarking
\end{keyword}
\end{frontmatter}

\begin{center}\small
\begin{tabular}{@{}rl@{}}
\textbf{Model} & \hfmodel \\
\textbf{Demo} & \hfspace \\
\textbf{Code and data} & \zenodo \\
\end{tabular}
\end{center}

\section{Introduction}\label{sec:intro}

Zero-shot voice cloning can now render a few seconds of someone's speech as new sentences in their voice, in dozens of
languages \citep{chen2025valle,ju2024naturalspeech3,chen2025f5tts,du2024cosyvoice2,zhou2026voxcpm2}. For Arabic, ``supported''
usually means Modern Standard Arabic (MSA), the written standard. Very few people speak it at home: everyday
speech in Egypt is Egyptian Arabic, with its own sounds, words and grammar. A system that reads an Egyptian
sentence with MSA or Levantine pronunciation produces every word and still sounds wrong to an Egyptian listener.
Numbers, prices and times have the same problem: \emph{7:30} is \ar{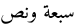} (``seven and a half'') in
Cairo, and the MSA reading is heard as foreign.

Open models are usually compared on intelligibility, the word or character error rate (WER, CER) of an automatic
speech recogniser run on the output, plus speaker similarity and a predicted quality score. This paper starts from
an observation made while choosing a base model for an Egyptian voice-cloning system: \textbf{for Egyptian Arabic,
none of these measures sees the dialect, and each of them, used to choose a base model, picks the wrong one.} Among
the open models whose weights allow a commercial product, \cbthree has the lowest Egyptian CER (\R{bk:cb-v3:cer}),
yet a dialect classifier labels only \R{bk:cb-v3:c1pct} of its Egyptian sentences Egyptian, against
\R{cal:lahgtna:c1pct} for real colloquial speech. \vox is labelled Egyptian \R{bk:voxcpm2:c1pct} of the time, but over
three seeds its CER and speaker similarity cannot be distinguished from \cbthree's, and its predicted quality is lower:
nothing in the standard metrics favours it. When texts and voices are resampled, selecting the base by lowest CER, by
highest similarity or by highest predicted quality lands on a model below the dialect bar in
\R{sel:eligible:cer:fail1}, \R{sel:eligible:ecapa:fail1} and \R{sel:eligible:dnsmos:fail1} of resamples. Our own
selection rule, committed before any model ran, ranked by CER and chose \cbthree; we amended it, with a dated record of the
reason, before building on the result (\cref{sec:protocol}).

We then build \BA on the model that a dialect-aware rule selects, without training: an Egyptian number and
symbol normaliser, a loanword policy for code-switched text, automatic reference transcription, reference
screening, and long-text chunking with checks. On held-out sentences over three seeds, \BA lowers Egyptian CER from
\R{s3:voxcpm2:egy_main:cer_best} to \R{s3:ba:egy_main:cer_best} and raises speaker similarity from
\R{s3:voxcpm2:egy_main:sim_ecapa} to \R{s3:ba:egy_main:sim_ecapa} relative to the same model used directly. Ablations
trace almost all of this measurable gain to the automatic reference transcript; the Egyptian number normaliser leaves
CER unchanged, because a recogniser writes an Egyptian and an MSA reading of a number as the same digits, a second,
small instance of the same blind spot. Every output carries an inaudible watermark, and the demo will not run without
a consent statement.

\paragraph{Contributions}
\begin{enumerate}[leftmargin=*]
  \item \textbf{The dissociation, stated as a selection failure.} On seven open voice-cloning models, Egyptian CER,
  speaker similarity and predicted quality are blind to the dialect, and selecting by any of them picks a base that
  fails a dialect bar calibrated on real colloquial speech. We quantify this with a bootstrap over texts and voices,
  two dialect classifiers trained on different data, three seeds, and a control for the dialect of the reference
  voice; native listeners confirm it, and two phonetic markers show what the low-CER models lose: \cbthree pronounces
  the Egyptian jiim as [g] in \R{df:cb-v3:jiim} of cases, against \R{df:lahgtna_eg:jiim} in real colloquial speech
  (\cref{sec:dissociation}).
  \item \textbf{A dialect-aware evaluation protocol} for dialectal voice cloning, with gates committed to version control
  before any model ran, every metric calibrated on real speech, and a dated record of the one gate
  amendment (\cref{sec:protocol}).
  \item \textbf{A licence-provenance audit} of the open Egyptian-capable systems, which shows that most cannot be
  built on commercially, including one whose permissive label hides a non-commercial parent (\cref{sec:systems}).
  \item \textbf{\BA, an inference-time engine for Egyptian Arabic} on unmodified \vox weights, with held-out
  results over three seeds, ablations of each component and a long-form test (\cref{sec:engine,sec:results}).
  \item \textbf{A consent-first release}: model, code and demo are public, uploads are not stored, and the
  watermark's robustness to \R{wm:att:n} kinds of audio processing is measured (\cref{sec:release}).
\end{enumerate}
\BA is not a new acoustic model, and we do not claim one: the paper's evidence concerns how such systems should be
chosen and evaluated for a dialect, and how far an engine around an unchanged model can go. A blind test with
\R{mlt:n} native Egyptian listeners confirms the dialect finding and rates \BA as Egyptian as its base model (no significant difference)
(\cref{sec:dissociation,sec:results}).

\paragraph{The name}
In ancient Egyptian belief, the \emph{ba} is the part of a person's soul that carries their personality and
individuality; it is usually drawn as a bird with a human head \citep{taylor2001death}. A voice is among the most
personal things a person has, and \BA exists to let people speak, in their own voice, in their own dialect. The Arabic
letter \ar{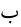} is read \emph{ba}; the project's mark draws it with a voice wave.

\paragraph{Openness}
Code, evaluation texts, per-utterance scores and all scripts that produce the paper's numbers are archived at \zenodo;
the engine source also ships with the demo.
The model is at \hfmodel and the demo at \hfspace. Reference voices from FLEURS \citep{conneau2023fleurs} are used for
measurement only; neither they nor their clones are redistributed (\cref{sec:release}).

\section{Related work}\label{sec:related}

\paragraph{Zero-shot voice cloning}
Codec language models \citep{chen2025valle}, factorised diffusion \citep{ju2024naturalspeech3}, flow matching
\citep{chen2025f5tts} and large-language-model backbones with speech tokens \citep{du2024cosyvoice,du2024cosyvoice2,
du2025cosyvoice3,hu2026qwen3tts,liao2024fishspeech,casanova2024xtts} clone a voice from a few seconds of reference
audio. Several open models list Arabic among their languages: \vox, a tokenizer-free 2B-parameter model trained on a
multilingual corpus and released under Apache-2.0 \citep{zhou2025voxcpm,zhou2026voxcpm2,openbmb2026voxcpm2card};
Chatterbox Multilingual (MIT) \citep{resemble2025chatterbox}; and OmniVoice, which covers hundreds of languages under
a non-commercial licence \citep{zhu2026omnivoice}. Their reports evaluate Arabic, if at all, on MSA test sets.

\paragraph{Egyptian and dialectal Arabic speech synthesis}
Doan et al.\ \citep{doan2024arabicdialects} fine-tune XTTS for Arabic dialects and observe that the fine-tunes
produce dialectal speech while their WER rises; they read the rise as a cost. Habibi \citep{chen2026habibi} trains
unified dialectal models and reports WER against two recognisers next to a dialect MOS from listeners; its Egyptian
results include a system with lower WER and a lower dialect MOS than a commercial system, which the authors do not
discuss. NileTTS \citep{khamis2026niletts} builds a 38-hour synthetic Egyptian corpus from two voices and evaluates
with Whisper WER and speaker similarity only. Community fine-tunes of Chatterbox and OmniVoice for Egyptian
\citep{namaa2026egyptiantts,oddadmix2026lahgtna,aly2026voicetut} report no dialect measurement. None of these works
compares systems on intelligibility and dialect at once, or asks which one a selection rule would choose.

\paragraph{Evaluating dialect and accent}
Recognition error rates are known to be unreliable for under-represented accents. Zhong et al.\ \citep{zhong2025accent}
state that WER has ``significant limitations'' for assessing such accents and recommend against WER, CER and UTMOS
for accent generation; their argument rests on English with an Edinburgh accent and on an assumed ranking of systems,
not on listener ratings of intelligibility. Their follow-up \citep{zhong2026segmental} shows that segment-level
listener annotations can rank systems differently from similarity ratings. Classifier-based evaluation of dialect
and accent is proposed by Voxlect \citep{feng2025voxlect}, which reports agreement with native ratings for
Mandarin dialects, and by Vox-Profile \citep{feng2025voxprofile} for accent preservation in voice conversion. For
Arabic, dialect identification has been benchmarked in the MGB challenges \citep{ali2017mgb3,ali2019mgb5}; we use
two public classifiers trained on different data \citep{abdullah2025tamyizcard,abdullah2025adivc,
ibrahimamin2025hubertadi}. Automatic MOS predictors are known to transfer poorly to new languages and domains
\citep{huang2022voicemos,cooper2023voicemos,kunesova2024zeroshotmos}, so we report DNSMOS \citep{reddy2021dnsmos,
reddy2022dnsmosp835} only as a secondary signal. We are not aware of prior work showing, for any dialect, that the
system with the lowest recognition error is the one judged least dialectal by classifiers and listeners alike, so
that selection by intelligibility picks the wrong model.

\paragraph{Watermarking and consent}
AudioSeal \citep{sanroman2024audioseal} and WavMark \citep{chen2023wavmark} embed detectable marks in generated
speech; AudioSeal is localised and fast, and is what \BA uses. Hutiri et al.\ \citep{hutiri2024notmyvoice} catalogue
harms of speech generators, including impersonation and non-consensual cloning, which motivate the release choices in
\cref{sec:release}.

\section{Systems and licence provenance}\label{sec:systems}

We screened every open voice-cloning model with Arabic support that we could find in November 2026, and checked
two things for each: the licence of the \emph{weights} (which often differs from the code's), and the licence of
whatever the weights were derived from. \Cref{tab:licences} shows the result. A model can serve as the base of a
system that its owner may later use commercially only if its weights are under a permissive licence; a fine-tune
cannot drop a non-commercial term of its parent, whatever its own label says.

\begin{table}[t]
\centering\small
\caption{Licence screening of open voice-cloning models with Arabic or Egyptian support. ``Measured'' marks the
systems in our bake-off; models marked ``reference only'' are measured but cannot be a base. Parameters in billions.}
\label{tab:licences}
\begin{adjustbox}{max width=\linewidth}
\begin{tabular}{@{}lllll@{}}
\toprule
Model & Params & Weights licence & Arabic & Role here \\
\midrule
\vox \citep{zhou2026voxcpm2} & 2.0 & Apache-2.0 & yes & measured; eligible \\
Chatterbox Multilingual V2 and V3 \citep{resemble2025chatterbox} & 0.5 & MIT & yes & measured; eligible \\
NAMAA-Egyptian-TTS \citep{namaa2026egyptiantts} & 0.5 & MIT (Chatterbox fine-tune; data undocumented) & Egyptian & measured; baseline \\
lahgtna-chatterbox-v1 \citep{oddadmix2026lahgtna} & 0.5 & MIT (Chatterbox fine-tune; data undocumented) & Egyptian & measured; baseline \\
OmniVoice \citep{zhu2026omnivoice} & -- & CC-BY-NC (code Apache-2.0) & yes & measured; reference only \\
VoiceTut-TTS \citep{aly2026voicetut} & -- & labelled Apache-2.0, parent CC-BY-NC & Egyptian & measured; reference only \\
Habibi, F5-TTS \citep{chen2026habibi,chen2025f5tts} & -- & CC-BY-NC-SA, CC-BY-NC & dialects & not measured \\
XTTS-v2 and its Egyptian fine-tunes \citep{casanova2024xtts} & -- & Coqui CPML (non-commercial) & MSA & not measured \\
Fish-Speech / OpenAudio S1 \citep{liao2024fishspeech} & -- & CC-BY-NC-SA & yes & not measured \\
CosyVoice 3, Qwen3-TTS \citep{du2025cosyvoice3,hu2026qwen3tts} & -- & Apache-2.0 & no & not applicable \\
\bottomrule
\end{tabular}
\end{adjustbox}
\end{table}

Two findings matter beyond this paper. First, most models that speak Egyptian at all are non-commercial, directly or
through their parent. Second, a permissive label on the Hub is not evidence: VoiceTut-TTS is tagged Apache-2.0 but is
fine-tuned from OmniVoice, whose weights are CC-BY-NC. The two Egyptian Chatterbox fine-tunes do not document their
training data, so their provenance cannot be checked; we use them as baselines, not as bases.

The bake-off covers seven models in nine configurations: the seven measured models in \cref{tab:licences}, plus
\vox with the reference transcript supplied (its ``prompt'' mode, which \BA uses) and Chatterbox V3 loaded through
the older PyPI package, kept as a diagnostic because the two loaders behave very differently
(\cref{app:tables}). Each runs with its published defaults.

\section{Evaluation protocol}\label{sec:protocol}

The protocol, its thresholds and the rule for choosing a base model were written down and committed to the
project's version control before any model was run (commit \texttt{1fb38a0}, 12 November 2026); the bake-off results
and the amendment described below were committed about seven hours later (\texttt{f6aab1c}). Every number in this paper is read by a script from a results file produced by a saved command
(\cref{app:claims}).

\paragraph{Texts}
Forty colloquial Egyptian sentences written for this study (12 everyday statements, 8 questions, 6 emotional, 8 with
digits, 6 long), a diacritised copy of ten of them, six Arabic--English code-switched sentences, twenty English and
twenty French sentences, and one passage of about 120 words per language. The digit sentences carry a hand-written
Egyptian spelled-out form, used as a second ASR reference. Ten Egyptian and six English sentences were set aside
before any engine experiment to tune \BA; all engine results are on the remaining \emph{held-out} sentences
(24 Egyptian, 6 with digits, 14 English). A second set of 24 long passages (8 per language) was written later for
the long-form test and never used for tuning.

\paragraph{Voices}
Twelve FLEURS speakers \citep{conneau2023fleurs}: six Egyptian (three male from the training split, because the
Egyptian test split is all female, and three female), three American English and three French. Each has a
reference clip of 8--15\,s and a second clip of the same speaker; each Egyptian text is spoken in three of the six
Egyptian voices. FLEURS is read speech, mostly MSA in register: of the six Egyptian reference clips, only
\R{ref:n:egyboth} are labelled Egyptian by both dialect classifiers below and \R{ref:n:msaboth} are labelled MSA by
both. This makes FLEURS a harder reference for colloquial cloning than everyday speech, and we test below whether the
main finding depends on it (\cref{sec:dissociation}).

\paragraph{Metrics and their calibration}
Every metric is also computed on real speech, so that a score on generated speech can be read against what the
metric gives for the real thing (\cref{tab:calibration}).
\begin{itemize}[leftmargin=*]
  \item \emph{Intelligibility:} CER (Egyptian) or WER (English, French) of Whisper large-v3 \citep{radford2023whisper}
  with the language forced, after normalisation (Arabic: diacritics removed, alef, yaa and taa marbuta unified,
  punctuation dropped). Its CER is \R{cal:lahgtna:cer} on colloquial Egyptian speech from the test split of
  lahgtna-v2 \citep{oddadmix2026lahgtnadata} and \R{cal:fleurs:cer} on read Egyptian FLEURS. lahgtna-v2 is a public
  dialectal ASR corpus whose transcripts mark laughter and breathing, as in natural conversation, but whose card does
  not document where the recordings come from; it is our reference for real colloquial speech. For comparison we also
  score NileTTS \citep{khamis2026niletts}, colloquial Egyptian generated by a commercial system (NotebookLM), which is
  synthetic and is never used as real speech (CER \R{cal:niletts:cer}).
  \item \emph{Speaker similarity:} cosine similarity between reference and output under ECAPA-TDNN
  \citep{desplanques2020ecapa,speechbrain2021ecapavoxceleb} and WavLM-SV \citep{chen2022wavlm,microsoft2022wavlmsv}. Two clips of
  the same real Egyptian speaker give \R{cal:spk:ceiling} (ECAPA ceiling); clips of different speakers give
  \R{cal:spk:floor}.
  \item \emph{Dialect:} the share of outputs whose top label is Egyptian under two independent classifiers:
  classifier~1, MMS-300M fine-tuned on MGB-3 ADI-5 broadcast speech \citep{abdullah2025tamyizcard,pratap2024mms}, and
  classifier~2, HuBERT fine-tuned on ADI-17 YouTube speech and QASR MSA \citep{ibrahimamin2025hubertadi}. Classifier~2
  was added after the bake-off, to test whether the dissociation depends on one model.
  \item \emph{Predicted quality:} DNSMOS P.808 \citep{reddy2021dnsmos}. It is trained on English and is reported
  only as a secondary signal.
  \item \emph{Failure:} no output, an empty or near-silent output, an output cut off at the model's length cap, or
  a speaking rate outside $[0.5\,P_5,\ 1.5\,P_{95}]$ of real speech in that language.
\end{itemize}

\begin{table}[t]
\centering\small
\caption{Metrics on calibration speech. The dialect classifiers separate colloquial Egyptian (lahgtna-v2) from read
Egyptian FLEURS, which is mostly MSA in register. NileTTS is synthetic colloquial speech from a commercial generator,
shown for comparison only: both classifiers label it Egyptian, so they do not reject synthetic speech as such.}
\label{tab:calibration}
\rawinput{generated/tab_calibration.tex}
\end{table}

\paragraph{Uncertainty}
Texts and voices are both sampled, so intervals come from a two-way bootstrap that resamples texts and voices
independently (10,000 resamples, 95\% percentile intervals); paired comparisons use the same resampling on
per-utterance differences, and the six primary tests are Holm-corrected. With three voices per language, intervals
are wide; we report them rather than hide them.

\paragraph{Gates, and the one amendment}
Three gates were fixed in advance. \textbf{G1} chooses the base: among licence-eligible systems with a failure
rate of at most 5\%, the lowest Egyptian CER wins, with ties broken by speaker similarity and then size.
\textbf{G2} decides whether a fine-tune ships (not used: no fine-tune was trained, see \cref{sec:engine}).
\textbf{G3} decides which languages the final system may list: per language, a failure rate of at most 5\%, CER
within 0.10 of the ASR's CER on real colloquial speech, similarity at least 80\% of the same-speaker ceiling, and,
for the label ``Egyptian Arabic'', a dialect share at least 60\% of the share on real colloquial Egyptian speech
(lahgtna-v2), that is \R{sel:bar:c1} under classifier~1 and \R{sel:bar:c2} under classifier~2.

Applied as written, G1 selected \cbthree. Its Egyptian outputs, however, fail G3's dialect bar
(\R{bk:cb-v3:c1pct} against a bar of \R{g1:bar} under classifier~1, the only classifier used at the time), so G1 would
have chosen a base that could not be called Egyptian without training data we do not have. We amended G1 to require G3's dialect bar before ranking on CER, recorded the
change with its date, its reason and the fact that it was made after seeing the results, and kept the original
outcome in the record. Under the amended rule \vox is the only eligible system that passes. The amendment is not a
detail of our process; it is the first evidence for the paper's main finding. Classifier~2, the bootstrap analyses
and the three-seed runs were all added after the amendment, as tests of it.

\section{Right words, wrong dialect}\label{sec:dissociation}

\begin{figure}[t]
\centering
\includegraphics[width=\linewidth]{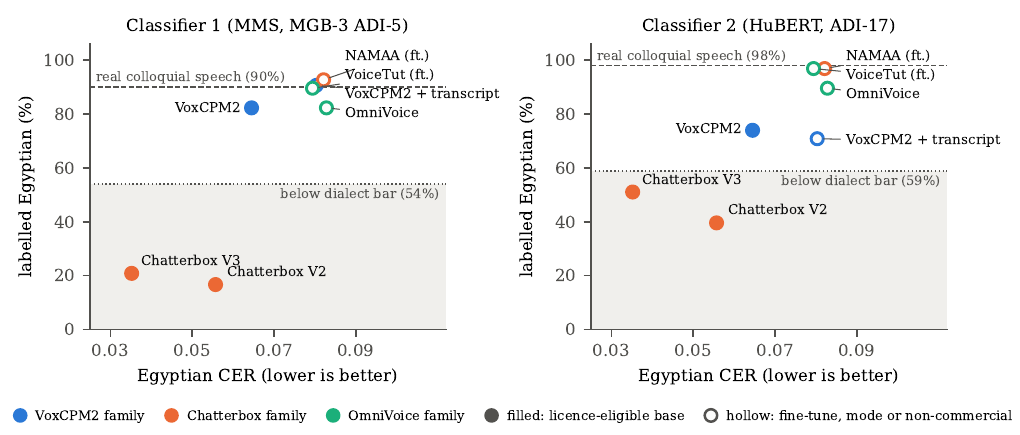}
\caption{Egyptian CER against the share of outputs labelled Egyptian, under two independent dialect classifiers
(bake-off, 96 utterances per system). Shaded: below the dialect bar, 60\% of the share on real colloquial speech. The
two lowest-CER systems are the two least Egyptian. Off the CER scale and not shown: \R{fig:offscale}.}
\label{fig:dissociation}
\end{figure}

\Cref{tab:bakeoff} and \cref{fig:dissociation} give the bake-off on the 32 non-digit Egyptian sentences, each spoken
in three Egyptian voices. The quantities a practitioner would look at first and the dialect do not agree.

\begin{table}[t]
\centering\small
\caption{Bake-off on colloquial Egyptian text (32 sentences $\times$ 3 voices $= 96$ utterances per system; one seed).
CER from Whisper large-v3 with a two-way bootstrap interval over texts and voices. ``Labelled Egyptian'': share of
outputs whose top label is Egyptian under each dialect classifier (real colloquial Egyptian speech:
\R{cal:lahgtna:c1pct} and \R{cal:lahgtna:c2pct}; dialect bar \R{sel:bar:c1} and \R{sel:bar:c2}). Listener: the author's
informal check on six sentences per system, rated Egyptian / partly / not Egyptian (one listener who knew the hypothesis;
the blind multi-listener test is in \cref{tab:listening}). $^\dagger$Non-commercial weights,
measured for reference only. Below the line: a diagnostic loader of Chatterbox V3. Intervals for every column are in
\cref{tab:bakeoff_full}.}
\label{tab:bakeoff}
\begin{adjustbox}{max width=\linewidth}
\rawinput{generated/tab_bakeoff.tex}
\end{adjustbox}
\end{table}

\paragraph{Lowest CER, least Egyptian}
\cbthree has the lowest CER of all systems (\R{bk:cb-v3:cer}), and Chatterbox~V2 the second lowest
(\R{bk:cb-v2:cer}). Classifier~1 labels only \R{bk:cb-v3:c1pct} and \R{bk:cb-v2:c1pct} of their outputs Egyptian,
against \R{cal:lahgtna:c1pct} for real colloquial Egyptian speech; most of the rest is labelled Levantine
(\R{lab:cb-v3:Levantine} for V3), Gulf (\R{lab:cb-v3:Gulf}) or MSA (\R{lab:cb-v3:MSA}). \vox has a higher CER
(\R{bk:voxcpm2:cer}), with an interval that overlaps \cbthree's, and is labelled Egyptian \R{bk:voxcpm2:c1pct} of the
time. Speaker similarity and predicted quality do not separate the bases either: \cbthree has the highest DNSMOS of
the three eligible bases and Chatterbox~V2 the highest similarity.

\paragraph{What each metric would choose}
Point estimates on 96 utterances could pick a winner by chance, so we ask how often a selection rule fails, not
whether it failed once. We resample texts and voices (two-way bootstrap, \R{sel:B} resamples, the same draw for every
system), apply each rule in every resample, and record whether the chosen system clears the dialect bar in that
resample (\cref{tab:selection}). Among the three licence-eligible bases, the decision G1 actually had to make, every
standard metric picks a Chatterbox model: lowest CER picks \R{sel:eligible:cer:pick} in \R{sel:eligible:cer:pickshare}
of resamples, and the chosen system fails the bar in \R{sel:eligible:cer:fail1} of resamples under classifier~1 and
\R{sel:eligible:cer:fail2} under classifier~2; highest similarity fails in \R{sel:eligible:ecapa:fail1} and
\R{sel:eligible:ecapa:fail2}, highest predicted quality in \R{sel:eligible:dnsmos:fail1} and
\R{sel:eligible:dnsmos:fail2}. Lowest CER among the systems that clear the bar picks \vox in
\R{sel:eligible:amended:pickshare} of resamples. Across all nine configurations, which include Egyptian fine-tunes and
non-commercial models, lowest CER still fails the bar in \R{sel:all:cer:fail1} of resamples (classifier~1), while
highest similarity happens to pick OmniVoice, a non-commercial model that clears it. The failure is therefore not that
every metric always points away from the dialect, but that none of them carries information about it, so which system
they pick depends on what else is in the pool.

\begin{table}[t]
\centering\small
\caption{What each selection rule picks, over \R{sel:B} two-way bootstrap resamples of the bake-off (texts and voices
resampled, the same draw for every system). Pick: the rule's choice on the full data. Picked: share of resamples in
which the rule chose that system. Fails bar: share of resamples in which the rule's choice, whichever it was, falls
below the dialect bar (\R{sel:bar:c1} for classifier~1, \R{sel:bar:c2} for classifier~2). Last row: the amended G1.
$^\dagger$Non-commercial weights.}
\label{tab:selection}
\begin{adjustbox}{max width=\linewidth}
\rawinput{generated/tab_selection.tex}
\end{adjustbox}
\end{table}

\paragraph{Three seeds on held-out sentences}
The bake-off has one seed per utterance. On the 24 held-out Egyptian sentences, each generated with three seeds, the
paired comparison of \vox and \cbthree gives a CER difference of \R{pt:voxcpm2_minus_cb-v3:egy_main:cer_best:diff}
(95\% CI \R{pt:voxcpm2_minus_cb-v3:egy_main:cer_best:ci}) and a similarity difference of
\R{pt:voxcpm2_minus_cb-v3:egy_main:sim_ecapa:diff} (CI \R{pt:voxcpm2_minus_cb-v3:egy_main:sim_ecapa:ci}): the two
cannot be told apart. DNSMOS prefers \cbthree (\R{pt:voxcpm2_minus_cb-v3:egy_main:mos_p808:diff}, CI
\R{pt:voxcpm2_minus_cb-v3:egy_main:mos_p808:ci}). The Egyptian share separates them by
\R{pt:voxcpm2_minus_cb-v3:egy_main:c1:diff} under classifier~1 (CI \R{pt:voxcpm2_minus_cb-v3:egy_main:c1:ci},
$\R{pt:voxcpm2_minus_cb-v3:egy_main:c1:pholm}$) and \R{pt:voxcpm2_minus_cb-v3:egy_main:c2:diff} under classifier~2
(CI \R{pt:voxcpm2_minus_cb-v3:egy_main:c2:ci}, $\R{pt:voxcpm2_minus_cb-v3:egy_main:c2:pholm}$). With three seeds,
lowest CER picks \cbthree in \R{sel3:cer:cbv3} of resamples and highest DNSMOS in \R{sel3:dnsmos:cbv3}.

\paragraph{No relation across systems}
Across the nine configurations, Spearman's rank correlation between CER and the Egyptian share is
\R{sel:rhoc1} under classifier~1 (bootstrap 95\% interval \R{sel:rhoc1:ci}) and \R{sel:rhoc2} under classifier~2
(\R{sel:rhoc2:ci}). Nine systems cannot rule out a moderate relation in either direction, and we do not rest the claim
on these coefficients; the selection analysis above is the direct test.

\paragraph{Two classifiers, trained on different data, agree}
The finding could be an artefact of one classifier. Classifier~2 was trained on different speech (YouTube rather
than broadcast) with a different backbone and label set. It is more generous to every system, but it ranks the
systems in nearly the same order (Spearman $\rho=\R{rank:c1c2:rho}$, $p=\R{rank:c1c2:p}$), and under it too both
Chatterbox bases fall below the dialect bar while \vox clears it. Per utterance the classifiers agree moderately
(Cohen's $\kappa=\R{kappa:real}$ on calibration speech, \R{kappa:gen} on generated speech), so we rely on system-level
shares, not on single labels.

\paragraph{Not an artefact of the reference voices}
FLEURS references are read and mostly MSA in register, so a system could sound un-Egyptian because it copies the
reference's register. Splitting the bake-off by the dialect of the reference clip itself does not remove the gap under
classifier~1: with the \R{ref:egy:nvoices} references that both classifiers label Egyptian, \cbthree is labelled
Egyptian \R{ref:cb-v3:egy:c1} of the time and \vox \R{ref:voxcpm2:egy:c1}; with the \R{ref:msa:nvoices} references
labelled MSA by both, \R{ref:cb-v3:msa:c1} and \R{ref:voxcpm2:msa:c1}. Classifier~2 is more sensitive to the reference:
with Egyptian references it labels \cbthree Egyptian \R{ref:cb-v3:egy:c2} of the time against \R{ref:voxcpm2:egy:c2}
for \vox, a smaller gap than with MSA references (\R{ref:cb-v3:msa:c2} against \R{ref:voxcpm2:msa:c2}). Two or three
voices per group make these intervals wide (\texttt{selection.md}); the direction holds in every cell, but how much a
colloquial reference helps a model without Egyptian training data is a question for colloquial reference recordings
(\cref{sec:limitations}).

\paragraph{Native listeners agree}
In a blind listening test, \R{mlt:complete} native Egyptian listeners who were not involved in the project each rated
24 generated sentences (six per system, in a Latin square over sentences and voices), four real colloquial clips as a
hidden anchor, two repeated clips and four speaker-similarity pairs (\cref{app:listening}); \R{mlt:excl} failed both
pre-specified quality checks, which leaves \R{mlt:n}. \Cref{tab:listening} gives the scores. Listeners heard \cbthree
as much less Egyptian than \vox and \BA, \R{mlt:cb-v3:egy} against \R{mlt:voxcpm2:egy} and \R{mlt:ba:egy} on a
five-point scale, and as less natural (\R{mlt:cb-v3:nat} against \R{mlt:voxcpm2:nat}). In a cumulative-link mixed
model with random effects for listener, voice and sentence, the difference between \vox and \cbthree is
\R{mlt:c:voxcpm2-cb-v3:egy:est} on the log-odds scale for Egyptian-ness (CI \R{mlt:c:voxcpm2-cb-v3:egy:ci},
\R{mlt:c:voxcpm2-cb-v3:egy:p} after Holm correction over the six planned contrasts) and
\R{mlt:c:voxcpm2-cb-v3:nat:est} for naturalness (CI \R{mlt:c:voxcpm2-cb-v3:nat:ci}). Listeners also reported a wrong,
missing or garbled word in \R{mlt:cb-v3:ww} of \cbthree's clips, the most of any system, although its CER is among the
lowest: words that a recogniser trained mostly on MSA accepts can still sound wrong to an Egyptian listener. Per system,
the mean Egyptian rating orders the four systems exactly as both classifiers do (Spearman \R{mlt:rho:c1} and
\R{mlt:rho:c2}, four systems) and not as CER does (\R{mlt:rho:cer}). Four systems are few for a rank correlation, so
after the test we also asked, in an analysis the protocol did not plan, whether the measures of each clip follow its
ratings. Across the \R{mlc:clips} rated generated clips (\R{mlc:perclip} ratings per clip on average), the probability
of Egyptian under either classifier correlates with the mean Egyptian rating (Spearman \R{mlc:rho:egy:p1}, CI
\R{mlc:rho:egy:p1:ci}, and \R{mlc:rho:egy:p2}, CI \R{mlc:rho:egy:p2:ci}; listener-and-sentence bootstrap) and CER does not
(\R{mlc:rho:egy:cer}, CI \R{mlc:rho:egy:cer:ci}); clips that classifier~1 labels Egyptian are rated
\R{mlc:mean:egy:egy1:yes} on average and the others \R{mlc:mean:egy:egy1:no}. Within a system the classifiers follow the
listeners only weakly (\R{mlc:rhow:egy:p1} and \R{mlc:rhow:egy:p2}, intervals that include zero): they measure the
dialect of a system, not of a single utterance. The result holds both for the
\R{mlt:dev:phones} listeners who used headphones or earbuds (\cbthree \R{mlt:dev:headphones_or_earbuds:cb-v3:egy},
\vox \R{mlt:dev:headphones_or_earbuds:voxcpm2:egy}) and for the \R{mlt:dev:speaker} who used loudspeakers
(\R{mlt:dev:loudspeaker:cb-v3:egy} and \R{mlt:dev:loudspeaker:voxcpm2:egy}). Real speech is rated
\R{mlt:real:egy}, no higher than the Egyptian systems; the real clips are spontaneous recordings of varying quality.
Agreement between listeners is moderate (Krippendorff's ordinal $\alpha$ \R{mlt:alpha:egy} for Egyptian-ness and
\R{mlt:alpha:nat} for naturalness, over \R{mlt:alpha:units} clips rated at least twice).

\begin{table}[t]
\centering\small
\caption{Blind listening test (\R{mlt:n} native Egyptian listeners after quality control). Mean ratings with
listener-and-sentence bootstrap 95\% intervals; ``wrong word heard'': share of clips for which the listener reported a
wrong, missing or garbled word; ``same speaker'': similarity to a second real clip of the cloned speaker (four pairs
per listener, one per system, so its intervals are wide). Systems and real speech were presented in a
random order with hidden names.}
\label{tab:listening}
\begin{tabular}{@{}lcccc@{}}
\toprule
system & Egyptian (1--5) & natural (1--5) & wrong word heard & same speaker (1--5) \\
\midrule
\BA & 3.84 {\scriptsize[3.37, 4.27]} & 3.42 {\scriptsize[2.88, 3.91]} & 23\% & 4.11 \\
\vox & 3.83 {\scriptsize[3.34, 4.27]} & 3.65 {\scriptsize[3.11, 4.13]} & 30\% & 3.44 \\
NAMAA & 3.85 {\scriptsize[3.29, 4.34]} & 3.35 {\scriptsize[2.73, 3.93]} & 36\% & 4.22 \\
\cbthree & 1.96 {\scriptsize[1.53, 2.50]} & 1.92 {\scriptsize[1.44, 2.45]} & 60\% & 3.56 \\
real speech & 3.76 {\scriptsize[2.94, 4.46]} & 3.51 {\scriptsize[2.62, 4.31]} & 29\% & -- \\
\bottomrule
\end{tabular}

\end{table}

\paragraph{Which features are lost}
The classifiers say that the dialect is wrong, not what is wrong. We therefore looked, after the main results, at two
textbook markers of Egyptian Arabic: jiim, pronounced [g] in Egyptian and [\textipa{dZ}] or [\textipa{Z}] in MSA and the Levantine and Gulf
dialects, and qaaf, a glottal stop in Egyptian (as in urban Levantine) and [q] in MSA. A multilingual phone recogniser
(wav2vec2 XLSR-53 fine-tuned on CommonVoice phones \citep{xu2022phoneme}) transcribes every clip, and we count the
share of [g] among the recognised [g], [\textipa{dZ}] and [\textipa{Z}] in clips whose text contains jiim, and the recognised [q] per qaaf
letter (\cref{tab:features}). The counts are not aligned to the letters, so they are calibrated on real speech like every
other measure: real colloquial Egyptian has jiim as [g] \R{df:lahgtna_eg:jiim} of the time and \R{df:lahgtna_eg:qaaf} [q]
per qaaf, while Egyptian speakers reading the mostly MSA FLEURS texts keep the [g] (\R{df:fleurs_ar_eg:jiim}) but say
qaaf as [q] (\R{df:fleurs_ar_eg:qaaf}). \cbthree and Chatterbox~V2 pronounce jiim as [g] only \R{df:cb-v3:jiim} and
\R{df:cb-v2:jiim} of the time and keep [q] for qaaf (\R{df:cb-v3:qaaf} and \R{df:cb-v2:qaaf}), whereas \vox is at the
level of real colloquial speech (\R{df:voxcpm2:jiim} and \R{df:voxcpm2:qaaf}; \vox $-$ \cbthree
\R{df:d:voxcpm2-cb-v3:jiim} points for jiim, CI \R{df:d:voxcpm2-cb-v3:jiim:ci}). Across the nine configurations the jiim
measure orders the systems like the classifiers (Spearman \R{df:rho:c1} and \R{df:rho:c2}) and not like CER
(\R{df:rho:cer}). The Chatterbox outputs thus combine a non-Egyptian jiim with an MSA qaaf, which fits the Levantine,
Gulf and MSA labels they receive; the lahgtna fine-tune has the Egyptian qaaf (\R{df:lahgtna:qaaf}) but not the jiim
(\R{df:lahgtna:jiim}). On the held-out sentences \BA keeps the features of its base (jiim \R{df:ba-ho:jiim} against
\R{df:voxcpm2-ho:jiim}).

\begin{table}[t]
\centering\small
\caption{Two markers of Egyptian Arabic in the outputs, from a multilingual phone recogniser: the share of [g] among the
recognised [g], [\textipa{dZ}] and [\textipa{Z}] in clips whose text contains jiim (Egyptian [g]; MSA, Levantine and Gulf [\textipa{dZ}] or [\textipa{Z}]), and
recognised [q] per qaaf letter (Egyptian [\textipa{P}]; MSA [q]). Two-way bootstrap 95\% intervals over sentences and voices
(real and reference speech: over clips). Added after the main results.}
\label{tab:features}
\begin{tabular}{@{}lcc@{}}
\toprule
 & jiim as [g] (\%) & [q] per qaaf \\
\midrule
\multicolumn{3}{@{}l}{\emph{Real and reference speech}} \\
Real colloquial Egyptian (lahgtna-v2) & 92 {\scriptsize[84, 98]} & 0.07 {\scriptsize[0.02, 0.12]} \\
Egyptian speakers, MSA text (FLEURS) & 81 {\scriptsize[67, 93]} & 0.84 {\scriptsize[0.66, 1.01]} \\
Synthetic colloquial (NileTTS) & 93 {\scriptsize[88, 97]} & 0.27 {\scriptsize[0.20, 0.35]} \\
\multicolumn{3}{@{}l}{\emph{Bake-off (32 sentences $\times$ 3 voices)}} \\
Chatterbox V3 & 20 {\scriptsize[4, 42]} & 0.44 {\scriptsize[0.19, 0.68]} \\
Chatterbox V2 & 9 {\scriptsize[0, 22]} & 0.51 {\scriptsize[0.27, 0.75]} \\
VoxCPM2 & 94 {\scriptsize[79, 100]} & 0.09 {\scriptsize[0.00, 0.25]} \\
VoxCPM2 + transcript & 96 {\scriptsize[83, 100]} & 0.23 {\scriptsize[0.04, 0.47]} \\
NAMAA (Chatterbox ft.) & 95 {\scriptsize[85, 100]} & 0.05 {\scriptsize[0.00, 0.14]} \\
lahgtna (Chatterbox ft.) & 35 {\scriptsize[18, 47]} & 0.06 {\scriptsize[0.00, 0.18]} \\
OmniVoice$^\dagger$ & 100 {\scriptsize[100, 100]} & 0.25 {\scriptsize[0.09, 0.50]} \\
VoiceTut$^\dagger$ & 98 {\scriptsize[91, 100]} & 0.17 {\scriptsize[0.04, 0.36]} \\
\multicolumn{3}{@{}l}{\emph{Held-out sentences (24 $\times$ 3)}} \\
VoxCPM2 & 95 {\scriptsize[79, 100]} & 0.10 {\scriptsize[0.00, 0.29]} \\
\BA & 96 {\scriptsize[85, 100]} & 0.13 {\scriptsize[0.00, 0.35]} \\
\bottomrule
\end{tabular}

\end{table}

\paragraph{Why}
The pattern fits the training data rather than the architecture. The three Chatterbox-based systems without documented
Egyptian training data (V3, V2 and the lahgtna fine-tune) are labelled Levantine more than anything else
(\R{lab:chat:lev} of their outputs together), while NAMAA, a Chatterbox fine-tune on Egyptian speech, is labelled
Egyptian \R{bk:namaa:c1pct} of the time. A recogniser trained mostly on MSA and pan-Arabic data transcribes Levantine-
or MSA-accented Egyptian sentences correctly: the words survive, the dialect does not, and CER cannot see the
difference. Accent may even help CER, since speech closer to the recogniser's training distribution is easier to
transcribe. Our data cannot separate these explanations, but neither rescues CER as a selection criterion.

\paragraph{Consequence for model selection}
A selection rule that ranks by intelligibility, similarity or predicted quality, as our own pre-specified gate G1 did
with CER, picks a base without regard to the dialect. For any product whose purpose is to speak a dialect, these
metrics have to be paired with a dialect measure calibrated on real dialectal speech and, where possible, native
listeners, and the bar should be fixed relative to the same measure on real speech, since classifiers differ in how
generous they are.

\section{BA: an inference-time engine for Egyptian Arabic}\label{sec:engine}

\vox already clears every G3 bar for Egyptian Arabic, English and French, so the planned fine-tune was not needed to
list Egyptian, and no Egyptian training data with a licence and provenance we could accept exists beyond two
synthetic voices (NileTTS). \BA therefore keeps the \vox weights unchanged and adds an engine around them. Each
component targets a problem seen in the bake-off; each default was chosen on the tuning sentences only. The
ablations in \cref{sec:results} show which of them move the automatic metrics.

\paragraph{Egyptian number and symbol normaliser}
Digits were the largest error source for every system: on sentences with numbers, CER rose for all of them, and
the listening check noted that ``in most systems the number is not said the Egyptian way''. The normaliser writes
numbers as Cairenes say them, never in MSA: cardinals up to the billions, years, dates, times (\emph{7:30}
$\rightarrow$ \ar{sab3a-wnoss}), prices with currencies, percentages, decimals and simple fractions, phone numbers
digit by digit, ordinals, counted plurals (\emph{4 days} $\rightarrow$ \ar{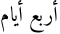}, with the Egyptian
counted form) and common symbols and abbreviations. Forms follow colloquial usage (\ar{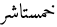} ``fifteen'',
\ar{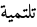} ``three hundred''), not MSA (\ar{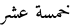}, \ar{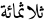}). English and French have
their own normalisers with the same coverage.

\paragraph{Loanword policy for code-switched text}
Egyptians mix English words into Arabic sentences. Left in Latin script, \vox reads them with English phonology;
written in Arabic script as Egyptians say them (\emph{meeting} $\rightarrow$ \ar{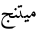}), they are read as part of
the Arabic sentence. \BA writes a list of common loanwords in Arabic script, spells short acronyms letter by letter
and leaves other Latin words as they are. On the tuning set this kept intelligibility level (canonical-script CER
\R{cs:keep:cer} kept vs \R{cs:arabic:cer} transliterated) and raised the Egyptian share from \R{cs:keep:c1pct} to
\R{cs:arabic:c1pct}.

\paragraph{Reference transcript}
\vox can condition on the reference audio alone or on the audio and its transcript. In the bake-off the transcript
raised speaker similarity from \R{bk:voxcpm2:ecapa} to \R{bk:voxcpm2-prompt:ecapa} and the Egyptian share from
\R{bk:voxcpm2:c1pct} to \R{bk:voxcpm2-prompt:c1pct}. Users rarely type what they said, so \BA transcribes the
reference with Whisper large-v3-turbo \citep{openai2024whisperturbo}, which on real colloquial Egyptian speech is
close to large-v3 (\R{asr:turbo:cer} vs \R{asr:large:cer} CER) at a fraction of the cost.

\paragraph{Reference preparation}
Uploads are converted to mono 16\,kHz, screened, and cut to the cleanest 6--15\,s window: long pauses are shortened
and the level is normalised. A recording is rejected, with a message the user can act on, if it is too short, too
noisy or clipped. The noise and clipping thresholds were set midway between the worst clean and the best degraded
references in a controlled test, and reject none of the \R{ref:clean:n} real clean clips we checked.

\paragraph{Long text}
\vox degrades on long inputs. \BA splits text into sentences, packs them into chunks of at most
\R{chunk:maxchars} characters without breaking a sentence, generates each chunk, checks its speaking rate and level
against the bands measured on real speech, retries a failing chunk up to twice with a new seed, and joins the chunks
with pauses that depend on the punctuation.

\paragraph{Generation settings and watermark}
Classifier-free guidance 2.0 and 10 diffusion steps, chosen by a six-setting sweep on the tuning sentences. Every
output is watermarked with AudioSeal \citep{sanroman2024audioseal} with a fixed 16-bit message: the mark is computed on
a 16\,kHz copy and added to the 48\,kHz output, leaving content above 8\,kHz untouched (\cref{sec:release}).

\paragraph{What \BA does not change}
No weights are modified. Any gain over \vox therefore comes from what the model is given (text, reference, transcript)
and how its output is checked, which the ablations in \cref{sec:results} separate.

\section{Results}\label{sec:results}

All engine results are on held-out sentences (\cref{sec:protocol}) with the bake-off's voices. ``\vox (plain)'' is
the same model driven directly with the reference audio, as in the bake-off.

\subsection{\BA against the base model and the Egyptian baselines}

\begin{table}[t]
\centering\small
\caption{Held-out Egyptian sentences over \R{s3:nseeds} seeds per utterance (mean and two-way bootstrap 95\% interval over
texts and voices; seeds of one utterance are kept together). NAMAA is the best Egyptian fine-tune with permissive
weights; Chatterbox V3 is the lowest-CER system of the bake-off.}
\label{tab:seeds}
\begin{adjustbox}{max width=\linewidth}
\rawinput{generated/tab_seeds.tex}
\end{adjustbox}
\end{table}

\Cref{tab:seeds} compares \BA with \vox (plain), NAMAA and \cbthree. Against its own base, \BA lowers Egyptian CER
from \R{s3:voxcpm2:egy_main:cer_best} to \R{s3:ba:egy_main:cer_best}
(paired difference \R{pt:ba_minus_voxcpm2:egy_main:cer_best:diff}, 95\% CI \R{pt:ba_minus_voxcpm2:egy_main:cer_best:ci},
$\R{pt:ba_minus_voxcpm2:egy_main:cer_best:pholm}$) and raises speaker similarity from
\R{s3:voxcpm2:egy_main:sim_ecapa} to \R{s3:ba:egy_main:sim_ecapa}
(\R{pt:ba_minus_voxcpm2:egy_main:sim_ecapa:diff}, CI \R{pt:ba_minus_voxcpm2:egy_main:sim_ecapa:ci},
$\R{pt:ba_minus_voxcpm2:egy_main:sim_ecapa:pholm}$). The Egyptian share also rises
(\R{pt:ba_minus_voxcpm2:egy_main:c1:diff} under classifier~1), but its interval includes zero
(\R{pt:ba_minus_voxcpm2:egy_main:c1:ci}); with three voices per condition, a difference of this size cannot be
resolved, and we do not claim it. \BA matches \cbthree on CER
(\R{pt:ba_minus_cb-v3:egy_main:cer_best:diff}, CI \R{pt:ba_minus_cb-v3:egy_main:cer_best:ci}) while being labelled
Egyptian far more often (\R{pt:ba_minus_cb-v3:egy_main:c1:diff}, CI \R{pt:ba_minus_cb-v3:egy_main:c1:ci}). In short,
\BA has the intelligibility of the lowest-CER system and the dialect of the Egyptian ones, with the highest speaker
similarity of the four. Predicted quality (DNSMOS) favours \cbthree
(\R{pt:ba_minus_cb-v3:egy_main:mos_p808:diff}, CI \R{pt:ba_minus_cb-v3:egy_main:mos_p808:ci}), as it does over \vox;
as an English-trained predictor it is a weak signal for Arabic \citep{kunesova2024zeroshotmos}, and its preference for
the least Egyptian system is one more instance of the blind spot in \cref{sec:dissociation}. \BA raises DNSMOS over
its own base (\R{pt:ba_minus_voxcpm2:egy_main:mos_p808:diff}, CI \R{pt:ba_minus_voxcpm2:egy_main:mos_p808:ci}).

\paragraph{Numbers}
On held-out sentences with digits, scored against the best of the spelled-out Egyptian form and the digit text,
\BA's CER is \R{s3:ba:egy_digits:cer_best} against \R{s3:voxcpm2:egy_digits:cer_best} for \vox (plain). CER here
understates the normaliser's effect, because a recogniser can transcribe an MSA reading of a number into the same
digits; whether the number \emph{sounds} Egyptian is a question for listeners (\cref{sec:limitations}).

\paragraph{Listeners}
In the listening test of \cref{sec:dissociation}, listeners rated \BA as Egyptian as its base \vox (\R{mlt:ba:egy}
and \R{mlt:voxcpm2:egy}; \BA $-$ \vox \R{mlt:c:ba-voxcpm2:egy:est} on the log-odds scale, CI
\R{mlt:c:ba-voxcpm2:egy:ci}, \R{mlt:c:ba-voxcpm2:egy:p} after correction) and somewhat less natural (\R{mlt:ba:nat}
against \R{mlt:voxcpm2:nat}; \R{mlt:c:ba-voxcpm2:nat:est}, CI \R{mlt:c:ba-voxcpm2:nat:ci}, \R{mlt:c:ba-voxcpm2:nat:p});
neither difference is significant, and the intervals do not exclude a small loss of naturalness. They reported a
wrong word less often for \BA than for \vox (\R{mlt:ba:ww} against \R{mlt:voxcpm2:ww} of clips), in line with its lower
CER, and rated it far above \cbthree on both scales (\R{mlt:c:ba-cb-v3:egy:est} and \R{mlt:c:ba-cb-v3:nat:est},
\R{mlt:c:ba-cb-v3:egy:p}). The engine thus keeps the dialect that the listeners hear in its base model.

\subsection{Ablations: where the gain comes from}

\begin{table}[t]
\centering\small
\caption{Ablations on held-out sentences (seed index 0, same utterances in every row). Each middle row removes one
component from \BA; the last row is \vox used directly. Bold: the paired 95\% interval of the difference from full
\BA excludes zero. CER$_\text{canon.}$: CER after mapping Latin and Arabic-script spellings of the same loanword to
one form. Egy.: share labelled Egyptian by classifier~1. Intervals for every cell are in \texttt{ablations.md}.}
\label{tab:ablation}
\begin{adjustbox}{max width=\linewidth}
\rawinput{generated/tab_ablation.tex}
\end{adjustbox}
\end{table}

\Cref{tab:ablation} removes one component at a time. One component carries almost all of the measurable gain: the
automatic reference transcript. Without it, Egyptian CER rises from \R{ab:full:egy_main:err} to
\R{ab:no_transcript:egy_main:err} (the paired interval includes zero), speaker similarity changes by
\R{ab:no_transcript:egy_main:sim_ecapa:diff} (CI \R{ab:no_transcript:egy_main:sim_ecapa:ci}), and on code-switched
sentences the Egyptian share falls from \R{ab:full:cs:c1} to \R{ab:no_transcript:cs:c1} while CER rises; in English,
similarity changes by \R{ab:no_transcript:en:sim_ecapa:diff}. Removing it accounts for about \R{ab:share:notrans:ecapa}
of \BA's similarity gain over \vox (plain) and \R{ab:share:notrans:cer} of its CER gain on Egyptian sentences.

The other components leave the automatic metrics unchanged. Reference preparation makes no measurable difference on
FLEURS references, which are already clean studio-quality clips; its job is to reject or repair the phone recordings
of real users, which this test set does not contain. The chunk check never triggered (\R{ab:chunk:retries} retries
in 150 utterances), so removing it would reproduce full \BA. Most telling for this paper, the Egyptian number
normaliser does not change CER on digit sentences (\R{ab:full:egy_digits:err} with it, \R{ab:no_normaliser:egy_digits:err}
without) and the loanword policy does not change canonical CER. Both change \emph{what is said}: without the
normaliser, \vox reads \emph{7:30} or \emph{15} as it sees fit (the bake-off listening check found that most systems did
not say numbers the Egyptian way), and the recogniser writes any reading back as the same digits. The metric that cannot see a dialect cannot see a dialectal number either. Whether
these components make the speech sound more Egyptian is a question for listeners, and we leave it to the listening
test rather than claim it.
\subsection{English, French and cross-language cloning}
All three languages pass G3 on held-out sentences. In English, \BA's WER is \R{ho:ba:en:wer} with no failures
(\R{ho:ba:en:fail}), and speaker similarity rises from \R{ho:voxcpm2:en:ecapa} for \vox (plain), below the G3 bar of
\R{g3:en:simbar}, to \R{ho:ba:en:ecapa}; plain \vox also produced empty outputs on \R{ho:voxcpm2:en:fail} English
sentences. In French, WER is \R{ho:ba:fr:wer} and similarity \R{ho:ba:fr:ecapa} (bar \R{g3:fr:simbar}). When an
Egyptian voice speaks English or French, similarity is \R{xl:cross_en:ba} and \R{xl:cross_fr:ba} for \BA against
\R{xl:cross_en:raw} and \R{xl:cross_fr:raw} for \vox (plain); the French figure sits at 80\% of the Egyptian
same-speaker ceiling, and the model card lists cross-language use as a limitation.

\subsection{Long text}
\Cref{tab:long} gives the 24 long passages written after the engine was frozen (8 per language, each in two voices,
\R{lf:ba:arz:audio_sec}\,s of Egyptian audio on average). Neither system failed on any passage, so this test does not
show the benefit of \BA's chunk checks that motivated them: \BA split Egyptian passages into
\R{lf:ba:arz:chunks} chunks on average (at most \R{chunk:maxchars} characters each) and no chunk needed a retry
(\R{lf:ba:retries} retries in all). Speaker similarity is higher with \BA in
all three languages (Egyptian \R{lfp:arz:sim_ecapa:diff}, CI \R{lfp:arz:sim_ecapa:ci}; English
\R{lfp:en:sim_ecapa:diff}, CI \R{lfp:en:sim_ecapa:ci}; French \R{lfp:fr:sim_ecapa:diff}, CI \R{lfp:fr:sim_ecapa:ci}),
as on short sentences. Error rates do not separate the systems, and they expose a measurement problem for long
synthetic Egyptian speech. Whisper's sequential long-form decoding fell into a repetition loop over the first 25\,s of
one \BA passage and returned one word about a hundred times (CER \R{lfw:clip:ba:arz02:seq}); transcribing the same
audio in pieces returns the passage. Re-scoring every long clip of both systems in $\sim$20\,s windows cut at pauses
repairs that clip (\R{lfw:clip:ba:arz02:win}) but breaks another passage for both systems, where Whisper rewrites the
colloquial opening into MSA and then loops (CER \R{lfw:clip:ba:arz05:win} for \BA and
\R{lfw:clip:voxcpm2:arz05:win} for \vox). The Egyptian CER difference between \BA and \vox is
\R{lfp:arz:err:diff} (CI \R{lfp:arz:err:ci}) under sequential decoding and \R{lfwp:arz:err_win:diff}
(CI \R{lfwp:arz:err_win:ci}) under windowed decoding; we draw no conclusion about long-form Egyptian CER from either.
Scoring long synthetic speech with Whisper needs loop detection or a second recogniser, and the rewriting of Egyptian
into MSA is the blind spot of \cref{sec:dissociation} inside the recogniser itself.

\begin{table}[t]
\centering\small
\caption{Long passages written after the engine was frozen (8 per language $\times$ 2 voices; one seed). Means with
two-way bootstrap 95\% intervals. Sequential ASR is the protocol's metric; windowed ASR transcribes $\sim$20\,s pieces
cut at pauses and is a secondary analysis. Egyptian: share labelled Egyptian by classifier~1.}
\label{tab:long}
\begin{adjustbox}{max width=\linewidth}
\rawinput{generated/tab_long.tex}
\end{adjustbox}
\end{table}

\subsection{Speed and memory}
On one NVIDIA A40, \BA loads in \R{bench:load}\,s, prepares a voice from a 10\,s recording in \R{bench:voice}\,s, and
speaks a \R{bench:arz:words}-word Egyptian sentence (\R{bench:arz:audio}\,s of audio) in \R{bench:arz:time}\,s and a
\R{bench:arzlong:words}-word passage (\R{bench:arzlong:audio}\,s) in \R{bench:arzlong:time}\,s, with a peak of
\R{bench:vram}\,GB of GPU memory. On two CPU threads \vox runs about \R{bk:voxcpm2:cpurtf} times slower than real
time, so the public demo needs a GPU.

\section{A consent-first release}\label{sec:release}

A voice is personal data, and a cloning system can be used to impersonate people
\citep{hutiri2024notmyvoice}. \BA's release follows from that.

\paragraph{What is published}
The engine (code and text normalisers), its configuration, the evaluation texts, per-utterance scores and all
scripts are public (\zenodo). The model repository (\hfmodel) serves the unchanged \vox weights with \BA's configuration and
package; the demo (\hfspace) runs the same code, so anyone can try \BA with their own voice. \BA's own work is under a non-commercial community licence with conditions against
impersonation and use without consent; \vox and the other components keep their own licences (Apache-2.0 and MIT),
which allow a derivative to carry stricter terms. The licence has not been reviewed by a lawyer, and we say so.

\paragraph{What is not published}
No FLEURS speaker's audio or clone is redistributed: those speakers licensed recordings for speech research, not
public demonstrations of their cloned voices saying new things. Samples on the model card clone two synthetic
Egyptian voices designed from a text description with \vox.

\paragraph{Consent and storage}
The demo does not generate until the user confirms, in Arabic and English, that the voice is theirs or that they
have the speaker's explicit permission. Uploads are copied to a per-request temporary directory that is deleted when
the request ends; the prepared voice lives only in the browser session's memory; no text or audio is logged, and
analytics are off.

\paragraph{Watermark}
Every output carries an AudioSeal watermark with a fixed 16-bit message. We tested it on the \R{wm:att:nwm} held-out
\BA outputs and on \R{wm:att:nclean} unwatermarked clips (\R{wm:att:nvox} plain \vox outputs of the same sentences and
\R{wm:att:nreal} calibration clips), each passed through \R{wm:att:n} kinds of processing (\cref{tab:watermark}). The
mark survived, detected in every clip, after MP3, AAC and Opus coding down to 16--32\,kbit/s, chains of codecs, the
telephone band, gain and loudness changes and clipping (\R{wm:att:nfull} of the \R{wm:att:n} conditions). It was
weakened by noise (babble at 10\,dB SNR: \R{wm:att:babble_10dB:det} detected; white noise at 10\,dB:
\R{wm:att:white_10dB:det}) and removed by any 5\% change of speed or tempo (\R{wm:att:speed_+5pct:det} detected),
although after a tempo change the 16-bit message was still decoded correctly in \R{wm:att:tempo_+5pct:bits} clips,
and across all conditions \R{wm:fp:bits} unwatermarked clips matched all 16 bits, so a detector that also checks
the message would recover these cases. No unwatermarked clip was flagged in
any condition (\R{wm:fp:det} of \R{wm:fp:n} tests; 95\% upper bound \R{wm:fp:hi}). A watermark helps platforms and
investigators identify \BA output; it does not stop someone who strips it, for example by changing the speed, or who
uses another system, and we do not present it as a safeguard on its own.

\section{Limitations}\label{sec:limitations}

\paragraph{Human judgement}
The listening test has \R{mlt:n} listeners after quality control, rating six sentences per system each, which is enough
for the large difference between \vox and \cbthree but not to show that \BA and \vox are equivalent; agreement between
listeners is moderate. It deviates from the protocol fixed in advance in three ways (\cref{app:listening}): the cloned
voices are the FLEURS speakers of the held-out set, the clips on which the automatic measures were computed, rather than
recordings of consenting volunteers; the page accepted loudspeakers as well as headphones, and half the listeners used
them (the results do not change with the device); and three of the twelve counterbalanced lists have no complete session
after quality control. Most listeners come from Upper Egypt. The test does not separate the contributions of the number
normaliser and the loanword policy, which would need sentences built for that purpose.

\paragraph{Reference voices}
FLEURS speakers read prepared text, mostly in an MSA register; only some of their clips are labelled Egyptian by the
classifiers. The dialect gap between the Chatterbox bases and \vox holds with references of either kind, but under
classifier~2 it is smaller with Egyptian-sounding references, and only two such voices exist in our set. Six Egyptian
voices, three per sentence, also make every interval wide. Colloquial references from consenting volunteers, recorded
with a written consent form, are needed both to narrow the intervals and to measure how much a colloquial
reference helps each model.

\paragraph{Calibration speech}
Our real colloquial reference, the lahgtna-v2 test split, is a public corpus whose card does not document where its
recordings come from. Its transcripts mark laughter and breathing, as natural speech does, but we could not verify its
origin. NileTTS, the other colloquial set, is synthetic (NotebookLM) and is used only for comparison.

\paragraph{Classifiers as dialect measures}
Both classifiers label real colloquial Egyptian speech as Egyptian most of the time and read MSA much less often, but
they are trained on broadcast and online speech, not on synthetic speech, and they disagree on many single utterances.
They label synthetic NileTTS speech Egyptian, so they do not reject synthetic speech as such. We use system-level
shares, set the bar relative to real speech, and report both classifiers.

\paragraph{Automatic speech recognition on long synthetic speech}
Whisper looped on one of 96 long clips with sequential decoding, and on one passage of both systems with windowed
decoding. We report both and draw no conclusion about long-form Egyptian CER; anyone scoring long synthetic speech
with Whisper should check for such loops.

\paragraph{Scope}
\BA adds no training; dialect features that \vox cannot produce, \BA cannot add. Results are for Egyptian Arabic,
English and French with the open systems available in November 2026; no commercial system was compared. The text
normaliser covers Cairene usage; other Egyptian varieties (for example Upper Egyptian) are not covered.

\paragraph{Misuse}
Despite the consent step and the watermark, a determined user can clone a voice without permission, and a 5\% speed
change removes the watermark. We release because the same technology is already public in less careful forms, and
because an open, measured Egyptian system helps people build, audit and detect such systems; this is a judgement, not
a guarantee.

\section{Conclusion}\label{sec:conclusion}

For Egyptian Arabic voice cloning, the measures a practitioner would reach for first, intelligibility, speaker
similarity and predicted quality, do not see the dialect. Used to choose a base among the licence-eligible open
models, each of them picks a model that fails a dialect bar calibrated on real colloquial speech in most resamples
of texts and voices, and our own pre-specified rule did exactly that. A rule that applies the dialect bar first
selects a different base, on which \BA, an inference-time engine for Egyptian text, references and long inputs,
reaches the intelligibility of the lowest-CER system while keeping the dialect, with no new training. For any dialect,
we recommend that evaluations report a dialect measure calibrated on real dialectal speech next to error rates, that
selection rules state the dialect bar before the first model is run, and that native listeners check the decision:
in our blind test they heard the lowest-CER model as far less Egyptian, exactly as the classifiers did.

\section*{Declaration of competing interest}
The author declares no competing financial interests or personal relationships that could have appeared to
influence the work reported in this paper.

\section*{Funding}
This research did not receive any specific grant from funding agencies in the public, commercial, or not-for-profit
sectors.

\section*{Data and code availability}
The code, evaluation texts, per-utterance scores and the scripts that produce every number, table and figure are
archived with the paper sources on Zenodo (\zenodo); the engine source also ships with the demo. The model is at \hfmodel and the demo at \hfspace. FLEURS \citep{conneau2023fleurs}, lahgtna-v2 \citep{oddadmix2026lahgtnadata}
and NileTTS \citep{khamis2026niletts} are public datasets; FLEURS reference clips and the audio cloned from them are not
redistributed (\cref{sec:release}).

\section*{Ethics}
\emph{Listening test.} Native Egyptian adults took part in the blind listening test (\cref{sec:dissociation},
\cref{app:listening}) as unpaid volunteers. The first page of the test stated the purpose of the study, that taking part was
voluntary and could be stopped at any time by closing the page, what would be stored, and that the results would be
published only in aggregate, and it gave a contact address; listeners confirmed that they were 18 or older and agreed to
take part before the first clip. The test asked for no name or contact details and its database stored no IP address:
each session holds a random identifier, the ratings and four coarse descriptors (age band, gender, governorate,
listening device). Individual answers are not published. Listeners heard speech cloned from FLEURS speakers, released for
speech research, and real clips from the public lahgtna-v2 corpus; they were asked not to record or share the clips, and
no new recordings of people were made. No institutional ethics review was sought: taking part was anonymous, voluntary and unpaid, consisted only of listening to short clips and rating them, carried no foreseeable risk beyond those of everyday life, and collected no information that identifies a person.

\emph{Voice cloning.} Voice cloning can impersonate people. The safeguards of the release (a consent statement in the
demo, no storage of uploads, an AudioSeal watermark on every output) and their limits are described in
\cref{sec:release}.

\section*{Declaration of generative AI and AI-assisted technologies in the manuscript preparation process}
During the preparation of this work, the author used Claude (Anthropic) for help with code and with the academic
writing. After using this tool, the author reviewed and edited the content as needed and takes full responsibility for
the content of the published article.

\bibliographystyle{elsarticle-num-names}
\bibliography{refs}

\begin{thebibliography}{48}
\expandafter\ifx\csname natexlab\endcsname\relax\def\natexlab#1{#1}\fi
\providecommand{\url}[1]{\texttt{#1}}
\providecommand{\href}[2]{#2}
\providecommand{\path}[1]{#1}
\providecommand{\DOIprefix}{doi:}
\providecommand{\ArXivprefix}{arXiv:}
\providecommand{\URLprefix}{URL: }
\providecommand{\Pubmedprefix}{pmid:}
\providecommand{\doi}[1]{\href{http://dx.doi.org/#1}{\path{#1}}}
\providecommand{\Pubmed}[1]{\href{pmid:#1}{\path{#1}}}
\providecommand{\bibinfo}[2]{#2}
\ifx\xfnm\relax \def\xfnm[#1]{\unskip,\space#1}\fi
\bibitem[{Chen et~al.(2025)Chen, Wang, Wu, Zhang, Zhou, Liu, Chen, Liu, Wang,
  Li, He, Zhao, and Wei}]{chen2025valle}
\bibinfo{author}{S.~Chen}, \bibinfo{author}{C.~Wang}, \bibinfo{author}{Y.~Wu},
  \bibinfo{author}{Z.~Zhang}, \bibinfo{author}{L.~Zhou},
  \bibinfo{author}{S.~Liu}, \bibinfo{author}{Z.~Chen},
  \bibinfo{author}{Y.~Liu}, \bibinfo{author}{H.~Wang}, \bibinfo{author}{J.~Li},
  \bibinfo{author}{L.~He}, \bibinfo{author}{S.~Zhao}, \bibinfo{author}{F.~Wei},
\newblock \bibinfo{title}{Neural codec language models are zero-shot text to
  speech synthesizers},
\newblock \bibinfo{journal}{IEEE Transactions on Audio, Speech and Language
  Processing} \bibinfo{volume}{33} (\bibinfo{year}{2025})
  \bibinfo{pages}{705--718}. \DOIprefix\doi{10.1109/TASLPRO.2025.3530270}.
  \href{http://arxiv.org/abs/2301.02111}{{\tt arXiv:2301.02111}}.
\bibitem[{Ju et~al.(2024)Ju, Wang, Shen, Tan, Xin, Yang, Liu, Leng, Song, Tang,
  Wu, Qin, Li, Ye, Zhang, Bian, He, Li, and Zhao}]{ju2024naturalspeech3}
\bibinfo{author}{Z.~Ju}, \bibinfo{author}{Y.~Wang}, \bibinfo{author}{K.~Shen},
  \bibinfo{author}{X.~Tan}, \bibinfo{author}{D.~Xin},
  \bibinfo{author}{D.~Yang}, \bibinfo{author}{E.~Liu},
  \bibinfo{author}{Y.~Leng}, \bibinfo{author}{K.~Song},
  \bibinfo{author}{S.~Tang}, \bibinfo{author}{Z.~Wu}, \bibinfo{author}{T.~Qin},
  \bibinfo{author}{X.~Li}, \bibinfo{author}{W.~Ye}, \bibinfo{author}{S.~Zhang},
  \bibinfo{author}{J.~Bian}, \bibinfo{author}{L.~He}, \bibinfo{author}{J.~Li},
  \bibinfo{author}{S.~Zhao},
\newblock \bibinfo{title}{{NaturalSpeech} 3: Zero-shot speech synthesis with
  factorized codec and diffusion models},
\newblock in: \bibinfo{booktitle}{Proceedings of the 41st International
  Conference on Machine Learning}, volume \bibinfo{volume}{235} of
  \textit{\bibinfo{series}{Proceedings of Machine Learning Research}},
  \bibinfo{year}{2024}, pp. \bibinfo{pages}{22605--22623}. \URLprefix
  \url{https://proceedings.mlr.press/v235/ju24b.html}.
  \href{http://arxiv.org/abs/2403.03100}{{\tt arXiv:2403.03100}}.
\bibitem[{Chen et~al.(2025)Chen, Niu, Ma, Deng, Wang, Zhao, Yu, and
  Chen}]{chen2025f5tts}
\bibinfo{author}{Y.~Chen}, \bibinfo{author}{Z.~Niu}, \bibinfo{author}{Z.~Ma},
  \bibinfo{author}{K.~Deng}, \bibinfo{author}{C.~Wang},
  \bibinfo{author}{J.~Zhao}, \bibinfo{author}{K.~Yu},
  \bibinfo{author}{X.~Chen},
\newblock \bibinfo{title}{{F5-TTS}: A fairytaler that fakes fluent and faithful
  speech with flow matching},
\newblock in: \bibinfo{booktitle}{Proceedings of the 63rd Annual Meeting of the
  Association for Computational Linguistics (Volume 1: Long Papers)},
  \bibinfo{publisher}{Association for Computational Linguistics},
  \bibinfo{address}{Vienna, Austria}, \bibinfo{year}{2025}, pp.
  \bibinfo{pages}{6255--6271}. \URLprefix
  \url{https://aclanthology.org/2025.acl-long.313/}.
  \DOIprefix\doi{10.18653/v1/2025.acl-long.313}.
\bibitem[{Du et~al.(2024)Du, Wang, Chen, Shi, Lv, Zhao, Gao, Yang, Gao, Wang,
  Yu, Liu, Sheng, Gu, Deng, Wang, Zhang, Yan, and Zhou}]{du2024cosyvoice2}
\bibinfo{author}{Z.~Du}, \bibinfo{author}{Y.~Wang}, \bibinfo{author}{Q.~Chen},
  \bibinfo{author}{X.~Shi}, \bibinfo{author}{X.~Lv}, \bibinfo{author}{T.~Zhao},
  \bibinfo{author}{Z.~Gao}, \bibinfo{author}{Y.~Yang},
  \bibinfo{author}{C.~Gao}, \bibinfo{author}{H.~Wang}, \bibinfo{author}{F.~Yu},
  \bibinfo{author}{H.~Liu}, \bibinfo{author}{Z.~Sheng},
  \bibinfo{author}{Y.~Gu}, \bibinfo{author}{C.~Deng},
  \bibinfo{author}{W.~Wang}, \bibinfo{author}{S.~Zhang},
  \bibinfo{author}{Z.~Yan}, \bibinfo{author}{J.~Zhou},
  \bibinfo{title}{{CosyVoice} 2: Scalable streaming speech synthesis with large
  language models}, \bibinfo{year}{2024}. \URLprefix
  \url{https://arxiv.org/abs/2412.10117}.
  \href{http://arxiv.org/abs/2412.10117}{{\tt arXiv:2412.10117}}.
\bibitem[{Zhou et~al.(2026)Zhou, Zeng, Liu, Li, Yu, Gui, Wu, Wang, Shen, Ye,
  Zhang, Zhou, Bai, Sun, Deng, Shi, Wu, and Liu}]{zhou2026voxcpm2}
\bibinfo{author}{Y.~Zhou}, \bibinfo{author}{G.~Zeng}, \bibinfo{author}{X.~Liu},
  \bibinfo{author}{X.~Li}, \bibinfo{author}{R.~Yu}, \bibinfo{author}{J.~Gui},
  \bibinfo{author}{J.~Wu}, \bibinfo{author}{Z.~Wang},
  \bibinfo{author}{X.~Shen}, \bibinfo{author}{R.~Ye},
  \bibinfo{author}{Z.~Zhang}, \bibinfo{author}{J.~Zhou},
  \bibinfo{author}{B.~Bai}, \bibinfo{author}{W.~Sun},
  \bibinfo{author}{M.~Deng}, \bibinfo{author}{Q.~Shi}, \bibinfo{author}{Z.~Wu},
  \bibinfo{author}{Z.~Liu}, \bibinfo{title}{{VoxCPM2} technical report},
  \bibinfo{year}{2026}. \URLprefix \url{https://arxiv.org/abs/2606.06928}.
  \href{http://arxiv.org/abs/2606.06928}{{\tt arXiv:2606.06928}}.
\bibitem[{Taylor(2001)}]{taylor2001death}
\bibinfo{author}{J.~H. Taylor}, \bibinfo{title}{Death and the Afterlife in
  Ancient {Egypt}}, \bibinfo{publisher}{British Museum Press},
  \bibinfo{address}{London}, \bibinfo{year}{2001}.
\bibitem[{Conneau et~al.(2023)Conneau, Ma, Khanuja, Zhang, Axelrod, Dalmia,
  Riesa, Rivera, and Bapna}]{conneau2023fleurs}
\bibinfo{author}{A.~Conneau}, \bibinfo{author}{M.~Ma},
  \bibinfo{author}{S.~Khanuja}, \bibinfo{author}{Y.~Zhang},
  \bibinfo{author}{V.~Axelrod}, \bibinfo{author}{S.~Dalmia},
  \bibinfo{author}{J.~Riesa}, \bibinfo{author}{C.~Rivera},
  \bibinfo{author}{A.~Bapna},
\newblock \bibinfo{title}{{FLEURS}: Few-shot learning evaluation of universal
  representations of speech},
\newblock in: \bibinfo{booktitle}{2022 IEEE Spoken Language Technology Workshop
  (SLT)}, \bibinfo{publisher}{IEEE}, \bibinfo{year}{2023}, pp.
  \bibinfo{pages}{798--805}. \DOIprefix\doi{10.1109/SLT54892.2023.10023141}.
\bibitem[{Du et~al.(2024)Du, Chen, Zhang, Hu, Lu, Yang, Hu, Zheng, Gu, Ma, Gao,
  and Yan}]{du2024cosyvoice}
\bibinfo{author}{Z.~Du}, \bibinfo{author}{Q.~Chen}, \bibinfo{author}{S.~Zhang},
  \bibinfo{author}{K.~Hu}, \bibinfo{author}{H.~Lu}, \bibinfo{author}{Y.~Yang},
  \bibinfo{author}{H.~Hu}, \bibinfo{author}{S.~Zheng}, \bibinfo{author}{Y.~Gu},
  \bibinfo{author}{Z.~Ma}, \bibinfo{author}{Z.~Gao}, \bibinfo{author}{Z.~Yan},
  \bibinfo{title}{{CosyVoice}: A scalable multilingual zero-shot text-to-speech
  synthesizer based on supervised semantic tokens}, \bibinfo{year}{2024}.
  \URLprefix \url{https://arxiv.org/abs/2407.05407}.
  \href{http://arxiv.org/abs/2407.05407}{{\tt arXiv:2407.05407}}.
\bibitem[{Du et~al.(2025)Du, Gao, Wang, Yu, Zhao, Wang, Lv, Wang, Ni, Shi, An,
  Yang, Li, Chen, Gao, Chen, Gu, Chen, Chen, Zhang, Wang, and
  Ye}]{du2025cosyvoice3}
\bibinfo{author}{Z.~Du}, \bibinfo{author}{C.~Gao}, \bibinfo{author}{Y.~Wang},
  \bibinfo{author}{F.~Yu}, \bibinfo{author}{T.~Zhao},
  \bibinfo{author}{H.~Wang}, \bibinfo{author}{X.~Lv},
  \bibinfo{author}{H.~Wang}, \bibinfo{author}{C.~Ni}, \bibinfo{author}{X.~Shi},
  \bibinfo{author}{K.~An}, \bibinfo{author}{G.~Yang}, \bibinfo{author}{Y.~Li},
  \bibinfo{author}{Y.~Chen}, \bibinfo{author}{Z.~Gao},
  \bibinfo{author}{Q.~Chen}, \bibinfo{author}{Y.~Gu},
  \bibinfo{author}{M.~Chen}, \bibinfo{author}{Y.~Chen},
  \bibinfo{author}{S.~Zhang}, \bibinfo{author}{W.~Wang},
  \bibinfo{author}{J.~Ye}, \bibinfo{title}{{CosyVoice} 3: Towards in-the-wild
  speech generation via scaling-up and post-training}, \bibinfo{year}{2025}.
  \URLprefix \url{https://arxiv.org/abs/2505.17589}.
  \href{http://arxiv.org/abs/2505.17589}{{\tt arXiv:2505.17589}}.
\bibitem[{Hu et~al.(2026)Hu, Zhu, He, Guo, Zhang, Wang, Guo, Jiang, Hao, Guo,
  Zhang, Zhang, Yang, Xu, Zhou, and Lin}]{hu2026qwen3tts}
\bibinfo{author}{H.~Hu}, \bibinfo{author}{X.~Zhu}, \bibinfo{author}{T.~He},
  \bibinfo{author}{D.~Guo}, \bibinfo{author}{B.~Zhang},
  \bibinfo{author}{X.~Wang}, \bibinfo{author}{Z.~Guo},
  \bibinfo{author}{Z.~Jiang}, \bibinfo{author}{H.~Hao},
  \bibinfo{author}{Z.~Guo}, \bibinfo{author}{X.~Zhang},
  \bibinfo{author}{P.~Zhang}, \bibinfo{author}{B.~Yang},
  \bibinfo{author}{J.~Xu}, \bibinfo{author}{J.~Zhou}, \bibinfo{author}{J.~Lin},
  \bibinfo{title}{{Qwen3-TTS} technical report}, \bibinfo{year}{2026}.
  \URLprefix \url{https://arxiv.org/abs/2601.15621}.
  \href{http://arxiv.org/abs/2601.15621}{{\tt arXiv:2601.15621}}.
\bibitem[{Liao et~al.(2024)Liao, Wang, Li, Cheng, Zhang, Zhou, and
  Xing}]{liao2024fishspeech}
\bibinfo{author}{S.~Liao}, \bibinfo{author}{Y.~Wang}, \bibinfo{author}{T.~Li},
  \bibinfo{author}{Y.~Cheng}, \bibinfo{author}{R.~Zhang},
  \bibinfo{author}{R.~Zhou}, \bibinfo{author}{Y.~Xing},
  \bibinfo{title}{{Fish-Speech}: Leveraging large language models for advanced
  multilingual text-to-speech synthesis}, \bibinfo{year}{2024}. \URLprefix
  \url{https://arxiv.org/abs/2411.01156}.
  \href{http://arxiv.org/abs/2411.01156}{{\tt arXiv:2411.01156}}.
\bibitem[{Casanova et~al.(2024)Casanova, Davis, G{\"o}lge, G{\"o}knar, Gulea,
  Hart, Aljafari, Meyer, Morais, Olayemi, and Weber}]{casanova2024xtts}
\bibinfo{author}{E.~Casanova}, \bibinfo{author}{K.~Davis},
  \bibinfo{author}{E.~G{\"o}lge}, \bibinfo{author}{G.~G{\"o}knar},
  \bibinfo{author}{I.~Gulea}, \bibinfo{author}{L.~Hart},
  \bibinfo{author}{A.~Aljafari}, \bibinfo{author}{J.~Meyer},
  \bibinfo{author}{R.~Morais}, \bibinfo{author}{S.~Olayemi},
  \bibinfo{author}{J.~Weber},
\newblock \bibinfo{title}{{XTTS}: a massively multilingual zero-shot
  text-to-speech model},
\newblock in: \bibinfo{booktitle}{Proc. Interspeech 2024},
  \bibinfo{publisher}{ISCA}, \bibinfo{year}{2024}, pp.
  \bibinfo{pages}{4978--4982}. \DOIprefix\doi{10.21437/Interspeech.2024-2016}.
\bibitem[{Zhou et~al.(2025)Zhou, Zeng, Liu, Li, Yu, Wang, Ye, Sun, Gui, Li, Wu,
  and Liu}]{zhou2025voxcpm}
\bibinfo{author}{Y.~Zhou}, \bibinfo{author}{G.~Zeng}, \bibinfo{author}{X.~Liu},
  \bibinfo{author}{X.~Li}, \bibinfo{author}{R.~Yu}, \bibinfo{author}{Z.~Wang},
  \bibinfo{author}{R.~Ye}, \bibinfo{author}{W.~Sun}, \bibinfo{author}{J.~Gui},
  \bibinfo{author}{K.~Li}, \bibinfo{author}{Z.~Wu}, \bibinfo{author}{Z.~Liu},
  \bibinfo{title}{{VoxCPM}: Tokenizer-free {TTS} for context-aware speech
  generation and true-to-life voice cloning}, \bibinfo{year}{2025}. \URLprefix
  \url{https://arxiv.org/abs/2509.24650}.
  \href{http://arxiv.org/abs/2509.24650}{{\tt arXiv:2509.24650}}.
\bibitem[{{OpenBMB}(2026)}]{openbmb2026voxcpm2card}
\bibinfo{author}{{OpenBMB}}, \bibinfo{title}{{VoxCPM2} (model card and
  weights)}, \bibinfo{howpublished}{Hugging Face model repository},
  \bibinfo{year}{2026}. \URLprefix
  \url{https://huggingface.co/openbmb/VoxCPM2}.
\bibitem[{{Resemble AI}(2025)}]{resemble2025chatterbox}
\bibinfo{author}{{Resemble AI}}, \bibinfo{title}{Chatterbox and chatterbox
  multilingual: open-source text-to-speech with zero-shot voice cloning},
  \bibinfo{howpublished}{\url{https://github.com/resemble-ai/chatterbox}},
  \bibinfo{year}{2025}.
\bibitem[{Zhu et~al.(2026)Zhu, Ye, Kang, Yao, Guo, Kuang, Han, Zhuang, Lin, and
  Povey}]{zhu2026omnivoice}
\bibinfo{author}{H.~Zhu}, \bibinfo{author}{L.~Ye}, \bibinfo{author}{W.~Kang},
  \bibinfo{author}{Z.~Yao}, \bibinfo{author}{L.~Guo},
  \bibinfo{author}{F.~Kuang}, \bibinfo{author}{Z.~Han},
  \bibinfo{author}{W.~Zhuang}, \bibinfo{author}{L.~Lin},
  \bibinfo{author}{D.~Povey}, \bibinfo{title}{{OmniVoice}: Towards omnilingual
  zero-shot text-to-speech with diffusion language models},
  \bibinfo{year}{2026}. \URLprefix \url{https://arxiv.org/abs/2604.00688}.
  \href{http://arxiv.org/abs/2604.00688}{{\tt arXiv:2604.00688}}.
\bibitem[{Doan et~al.(2024)Doan, Waheed, and
  Abdul-Mageed}]{doan2024arabicdialects}
\bibinfo{author}{K.~D. Doan}, \bibinfo{author}{A.~Waheed},
  \bibinfo{author}{M.~Abdul-Mageed}, \bibinfo{title}{Towards zero-shot
  text-to-speech for {Arabic} dialects}, \bibinfo{year}{2024}.
  \href{http://arxiv.org/abs/2406.16751}{{\tt arXiv:2406.16751}}.
\bibitem[{Chen et~al.(2026)Chen, Liu, Tu, Niu, Liang, Qiang, Zhang, Yu, and
  Chen}]{chen2026habibi}
\bibinfo{author}{Y.~Chen}, \bibinfo{author}{J.~Liu}, \bibinfo{author}{Y.~Tu},
  \bibinfo{author}{Z.~Niu}, \bibinfo{author}{Y.~Liang},
  \bibinfo{author}{C.~Qiang}, \bibinfo{author}{C.~Zhang},
  \bibinfo{author}{K.~Yu}, \bibinfo{author}{X.~Chen}, \bibinfo{title}{Habibi:
  Laying the open-source foundation of unified-dialectal {Arabic} speech
  synthesis}, \bibinfo{year}{2026}. \URLprefix
  \url{https://arxiv.org/abs/2601.13802}.
  \href{http://arxiv.org/abs/2601.13802}{{\tt arXiv:2601.13802}}.
\bibitem[{Khamis and Ahmed(2026)}]{khamis2026niletts}
\bibinfo{author}{A.~Khamis}, \bibinfo{author}{H.~A. Ahmed},
\newblock \bibinfo{title}{{LLM}-to-speech: A synthetic data pipeline for
  training dialectal text-to-speech models},
\newblock in: \bibinfo{booktitle}{Proceedings of the 2nd Workshop on {NLP} for
  Languages Using {Arabic} Script}, \bibinfo{publisher}{Association for
  Computational Linguistics}, \bibinfo{address}{Rabat, Morocco},
  \bibinfo{year}{2026}, pp. \bibinfo{pages}{47--54}. \URLprefix
  \url{https://aclanthology.org/2026.abjadnlp-1.6/}.
  \DOIprefix\doi{10.18653/v1/2026.abjadnlp-1.6}.
\bibitem[{{NAMAA Community}(2026)}]{namaa2026egyptiantts}
\bibinfo{author}{{NAMAA Community}}, \bibinfo{title}{{NAMAA-Egyptian-TTS}:
  {Egyptian} dialect text-to-speech}, \bibinfo{howpublished}{Hugging Face model
  repository}, \bibinfo{year}{2026}. \URLprefix
  \url{https://huggingface.co/NAMAA-Space/NAMAA-Egyptian-TTS}.
\bibitem[{{oddadmix}(2026)}]{oddadmix2026lahgtna}
\bibinfo{author}{{oddadmix}}, \bibinfo{title}{lahgtna-chatterbox-v1: {Arabic}
  dialect text-to-speech model}, \bibinfo{howpublished}{Hugging Face model
  repository}, \bibinfo{year}{2026}. \URLprefix
  \url{https://huggingface.co/oddadmix/lahgtna-chatterbox-v1}.
\bibitem[{Aly(2026)}]{aly2026voicetut}
\bibinfo{author}{M.~Aly}, \bibinfo{title}{{VoiceTut-TTS}: {Egyptian} {Arabic}
  \& code-switching text-to-speech}, \bibinfo{howpublished}{Hugging Face model
  repository; fine-tuned from OmniVoice}, \bibinfo{year}{2026}. \URLprefix
  \url{https://huggingface.co/mohammedaly22/VoiceTut-TTS}.
\bibitem[{Zhong et~al.(2025)Zhong, Liu, Wells, and Richmond}]{zhong2025accent}
\bibinfo{author}{J.~Zhong}, \bibinfo{author}{S.~Liu},
  \bibinfo{author}{D.~Wells}, \bibinfo{author}{K.~Richmond},
\newblock \bibinfo{title}{Pairwise evaluation of accent similarity in speech
  synthesis},
\newblock in: \bibinfo{booktitle}{Proc. Interspeech 2025},
  \bibinfo{year}{2025}. \bibinfo{note}{ArXiv:2505.14410}.
\bibitem[{Zhong et~al.(2026)Zhong, Ross, Lai, and
  Richmond}]{zhong2026segmental}
\bibinfo{author}{J.~Zhong}, \bibinfo{author}{A.~Ross},
  \bibinfo{author}{C.~Lai}, \bibinfo{author}{K.~Richmond},
  \bibinfo{title}{Beyond utterance-level speaker similarity: Perception-aligned
  segmental evaluation of accent in speech generation}, \bibinfo{year}{2026}.
  \href{http://arxiv.org/abs/2610.37912}{{\tt arXiv:2610.37912}}.
\bibitem[{Feng et~al.(2025{\natexlab{a}})Feng, Huang, Xu, Shi, Lertpetchpun,
  Lee, Lee, Byrd, and Narayanan}]{feng2025voxlect}
\bibinfo{author}{T.~Feng}, \bibinfo{author}{K.~Huang}, \bibinfo{author}{A.~Xu},
  \bibinfo{author}{X.~Shi}, \bibinfo{author}{T.~Lertpetchpun},
  \bibinfo{author}{J.~Lee}, \bibinfo{author}{Y.~Lee},
  \bibinfo{author}{D.~Byrd}, \bibinfo{author}{S.~Narayanan},
  \bibinfo{title}{Voxlect: A speech foundation model benchmark for modeling
  dialects and regional languages around the globe},
  \bibinfo{year}{2025}{\natexlab{a}}.
  \href{http://arxiv.org/abs/2508.01691}{{\tt arXiv:2508.01691}}.
\bibitem[{Feng et~al.(2025{\natexlab{b}})Feng, Lee, Xu, Lee, Lertpetchpun, Shi,
  Wang, Thebaud, Moro-Velazquez, Byrd, Dehak, and
  Narayanan}]{feng2025voxprofile}
\bibinfo{author}{T.~Feng}, \bibinfo{author}{J.~Lee}, \bibinfo{author}{A.~Xu},
  \bibinfo{author}{Y.~Lee}, \bibinfo{author}{T.~Lertpetchpun},
  \bibinfo{author}{X.~Shi}, \bibinfo{author}{H.~Wang},
  \bibinfo{author}{T.~Thebaud}, \bibinfo{author}{L.~Moro-Velazquez},
  \bibinfo{author}{D.~Byrd}, \bibinfo{author}{N.~Dehak},
  \bibinfo{author}{S.~Narayanan}, \bibinfo{title}{{Vox-Profile}: A speech
  foundation model benchmark for characterizing diverse speaker traits and
  speech properties}, \bibinfo{year}{2025}{\natexlab{b}}.
  \href{http://arxiv.org/abs/2505.14648}{{\tt arXiv:2505.14648}}.
\bibitem[{Ali et~al.(2017)Ali, Vogel, and Renals}]{ali2017mgb3}
\bibinfo{author}{A.~Ali}, \bibinfo{author}{S.~Vogel},
  \bibinfo{author}{S.~Renals},
\newblock \bibinfo{title}{Speech recognition challenge in the wild: {Arabic}
  {MGB}-3},
\newblock in: \bibinfo{booktitle}{2017 IEEE Automatic Speech Recognition and
  Understanding Workshop (ASRU)}, \bibinfo{publisher}{IEEE},
  \bibinfo{year}{2017}, pp. \bibinfo{pages}{316--322}.
  \DOIprefix\doi{10.1109/ASRU.2017.8268952}.
\bibitem[{Ali et~al.(2019)Ali, Shon, Samih, Mubarak, Abdelali, Glass, Renals,
  and Choukri}]{ali2019mgb5}
\bibinfo{author}{A.~Ali}, \bibinfo{author}{S.~Shon},
  \bibinfo{author}{Y.~Samih}, \bibinfo{author}{H.~Mubarak},
  \bibinfo{author}{A.~Abdelali}, \bibinfo{author}{J.~Glass},
  \bibinfo{author}{S.~Renals}, \bibinfo{author}{K.~Choukri},
\newblock \bibinfo{title}{The {MGB}-5 challenge: Recognition and dialect
  identification of dialectal {Arabic} speech},
\newblock in: \bibinfo{booktitle}{2019 IEEE Automatic Speech Recognition and
  Understanding Workshop (ASRU)}, \bibinfo{publisher}{IEEE},
  \bibinfo{year}{2019}, pp. \bibinfo{pages}{1026--1033}.
  \DOIprefix\doi{10.1109/ASRU46091.2019.9003960}.
\bibitem[{Abdullah and Baas(2025)}]{abdullah2025tamyizcard}
\bibinfo{author}{B.~M. Abdullah}, \bibinfo{author}{M.~Baas},
  \bibinfo{title}{mms-300m-arabic-dialect-identifier (tamy{\"i}z-{ADI5}) (model
  card)}, \bibinfo{howpublished}{Hugging Face model repository},
  \bibinfo{year}{2025}. \URLprefix
  \url{https://huggingface.co/badrex/mms-300m-arabic-dialect-identifier}.
\bibitem[{Abdullah et~al.(2025)Abdullah, Baas, M{\"o}bius, and
  Klakow}]{abdullah2025adivc}
\bibinfo{author}{B.~M. Abdullah}, \bibinfo{author}{M.~Baas},
  \bibinfo{author}{B.~M{\"o}bius}, \bibinfo{author}{D.~Klakow},
\newblock \bibinfo{title}{Voice conversion improves cross-domain robustness for
  spoken {Arabic} dialect identification},
\newblock in: \bibinfo{booktitle}{Proc. Interspeech 2025},
  \bibinfo{year}{2025}. \URLprefix \url{https://arxiv.org/abs/2505.24713}.
  \href{http://arxiv.org/abs/2505.24713}{{\tt arXiv:2505.24713}}.
\bibitem[{{IbrahimAmin}(2025)}]{ibrahimamin2025hubertadi}
\bibinfo{author}{{IbrahimAmin}},
  \bibinfo{title}{hubert-arabic-spoken-dialect-classifier (model card)},
  \bibinfo{howpublished}{\url{https://huggingface.co/IbrahimAmin/hubert-arabic-spoken-dialect-classifier}},
  \bibinfo{year}{2025}. \bibinfo{note}{Hugging Face model, revision 4287455
  (card last updated May 2025)}.
\bibitem[{Huang et~al.(2022)Huang, Cooper, Tsao, Wang, Toda, and
  Yamagishi}]{huang2022voicemos}
\bibinfo{author}{W.-C. Huang}, \bibinfo{author}{E.~Cooper},
  \bibinfo{author}{Y.~Tsao}, \bibinfo{author}{H.-M. Wang},
  \bibinfo{author}{T.~Toda}, \bibinfo{author}{J.~Yamagishi},
\newblock \bibinfo{title}{The {VoiceMOS} challenge 2022},
\newblock in: \bibinfo{booktitle}{Proc. Interspeech 2022},
  \bibinfo{publisher}{ISCA}, \bibinfo{year}{2022}, pp.
  \bibinfo{pages}{4536--4540}. \DOIprefix\doi{10.21437/Interspeech.2022-970}.
\bibitem[{Cooper et~al.(2023)Cooper, Huang, Tsao, Wang, Toda, and
  Yamagishi}]{cooper2023voicemos}
\bibinfo{author}{E.~Cooper}, \bibinfo{author}{W.-C. Huang},
  \bibinfo{author}{Y.~Tsao}, \bibinfo{author}{H.-M. Wang},
  \bibinfo{author}{T.~Toda}, \bibinfo{author}{J.~Yamagishi},
\newblock \bibinfo{title}{The {VoiceMOS} challenge 2023: Zero-shot subjective
  speech quality prediction for multiple domains},
\newblock in: \bibinfo{booktitle}{2023 IEEE Automatic Speech Recognition and
  Understanding Workshop (ASRU)}, \bibinfo{publisher}{IEEE},
  \bibinfo{year}{2023}, pp. \bibinfo{pages}{1--7}.
  \DOIprefix\doi{10.1109/ASRU57964.2023.10389763}.
\bibitem[{Kune{\v{s}}ov{\'a} et~al.(2024)Kune{\v{s}}ov{\'a}, Lehe{\v{c}}ka,
  Mich{\'a}lek, Matou{\v{s}}ek, and {\v{S}}vec}]{kunesova2024zeroshotmos}
\bibinfo{author}{M.~Kune{\v{s}}ov{\'a}}, \bibinfo{author}{J.~Lehe{\v{c}}ka},
  \bibinfo{author}{J.~Mich{\'a}lek}, \bibinfo{author}{J.~Matou{\v{s}}ek},
  \bibinfo{author}{J.~{\v{S}}vec},
\newblock \bibinfo{title}{Zero-shot out-of-domain is no joke: Lessons learned
  in the {VoiceMOS} 2023 {MOS} prediction challenge},
\newblock in: \bibinfo{booktitle}{Proc. Interspeech 2024},
  \bibinfo{publisher}{ISCA}, \bibinfo{year}{2024}, pp.
  \bibinfo{pages}{4913--4917}. \DOIprefix\doi{10.21437/Interspeech.2024-400}.
\bibitem[{Reddy et~al.(2021)Reddy, Gopal, and Cutler}]{reddy2021dnsmos}
\bibinfo{author}{C.~K.~A. Reddy}, \bibinfo{author}{V.~Gopal},
  \bibinfo{author}{R.~Cutler},
\newblock \bibinfo{title}{{DNSMOS}: A non-intrusive perceptual objective speech
  quality metric to evaluate noise suppressors},
\newblock in: \bibinfo{booktitle}{ICASSP 2021 -- 2021 IEEE International
  Conference on Acoustics, Speech and Signal Processing (ICASSP)},
  \bibinfo{publisher}{IEEE}, \bibinfo{year}{2021}, pp.
  \bibinfo{pages}{6493--6497}.
  \DOIprefix\doi{10.1109/ICASSP39728.2021.9414878}.
\bibitem[{Reddy et~al.(2022)Reddy, Gopal, and Cutler}]{reddy2022dnsmosp835}
\bibinfo{author}{C.~K.~A. Reddy}, \bibinfo{author}{V.~Gopal},
  \bibinfo{author}{R.~Cutler},
\newblock \bibinfo{title}{{DNSMOS} {P.835}: A non-intrusive perceptual
  objective speech quality metric to evaluate noise suppressors},
\newblock in: \bibinfo{booktitle}{ICASSP 2022 -- 2022 IEEE International
  Conference on Acoustics, Speech and Signal Processing (ICASSP)},
  \bibinfo{publisher}{IEEE}, \bibinfo{year}{2022}, pp.
  \bibinfo{pages}{886--890}. \DOIprefix\doi{10.1109/ICASSP43922.2022.9746108}.
\bibitem[{San~Roman et~al.(2024)San~Roman, Fernandez, Elsahar, D{\'e}fossez,
  Furon, and Tran}]{sanroman2024audioseal}
\bibinfo{author}{R.~San~Roman}, \bibinfo{author}{P.~Fernandez},
  \bibinfo{author}{H.~Elsahar}, \bibinfo{author}{A.~D{\'e}fossez},
  \bibinfo{author}{T.~Furon}, \bibinfo{author}{T.~Tran},
\newblock \bibinfo{title}{Proactive detection of voice cloning with localized
  watermarking},
\newblock in: \bibinfo{booktitle}{Proceedings of the 41st International
  Conference on Machine Learning}, volume \bibinfo{volume}{235} of
  \textit{\bibinfo{series}{Proceedings of Machine Learning Research}},
  \bibinfo{year}{2024}, pp. \bibinfo{pages}{43180--43196}. \URLprefix
  \url{https://proceedings.mlr.press/v235/san-roman24a.html}.
\bibitem[{Chen et~al.(2023)Chen, Wu, Liu, Liu, Du, and Wei}]{chen2023wavmark}
\bibinfo{author}{G.~Chen}, \bibinfo{author}{Y.~Wu}, \bibinfo{author}{S.~Liu},
  \bibinfo{author}{T.~Liu}, \bibinfo{author}{X.~Du}, \bibinfo{author}{F.~Wei},
  \bibinfo{title}{{WavMark}: Watermarking for audio generation},
  \bibinfo{year}{2023}. \URLprefix \url{https://arxiv.org/abs/2308.12770}.
  \href{http://arxiv.org/abs/2308.12770}{{\tt arXiv:2308.12770}}.
\bibitem[{Hutiri et~al.(2024)Hutiri, Papakyriakopoulos, and
  Xiang}]{hutiri2024notmyvoice}
\bibinfo{author}{W.~Hutiri}, \bibinfo{author}{O.~Papakyriakopoulos},
  \bibinfo{author}{A.~Xiang},
\newblock \bibinfo{title}{Not my voice! {A} taxonomy of ethical and safety
  harms of speech generators},
\newblock in: \bibinfo{booktitle}{Proceedings of the 2024 ACM Conference on
  Fairness, Accountability, and Transparency (FAccT '24)},
  \bibinfo{publisher}{ACM}, \bibinfo{year}{2024}, pp.
  \bibinfo{pages}{359--376}. \DOIprefix\doi{10.1145/3630106.3658911}.
\bibitem[{Radford et~al.(2023)Radford, Kim, Xu, Brockman, McLeavey, and
  Sutskever}]{radford2023whisper}
\bibinfo{author}{A.~Radford}, \bibinfo{author}{J.~W. Kim},
  \bibinfo{author}{T.~Xu}, \bibinfo{author}{G.~Brockman},
  \bibinfo{author}{C.~McLeavey}, \bibinfo{author}{I.~Sutskever},
\newblock \bibinfo{title}{Robust speech recognition via large-scale weak
  supervision},
\newblock in: \bibinfo{booktitle}{Proceedings of the 40th International
  Conference on Machine Learning}, volume \bibinfo{volume}{202} of
  \textit{\bibinfo{series}{Proceedings of Machine Learning Research}},
  \bibinfo{year}{2023}, pp. \bibinfo{pages}{28492--28518}. \URLprefix
  \url{https://proceedings.mlr.press/v202/radford23a.html}.
\bibitem[{{oddadmix}(2026)}]{oddadmix2026lahgtnadata}
\bibinfo{author}{{oddadmix}}, \bibinfo{title}{dialectal-arabic-lahgtna-v2:
  Multi-dialect {Arabic} speech dataset}, \bibinfo{howpublished}{Hugging Face
  dataset repository}, \bibinfo{year}{2026}. \URLprefix
  \url{https://huggingface.co/datasets/oddadmix/dialectal-arabic-lahgtna-v2}.
\bibitem[{Desplanques et~al.(2020)Desplanques, Thienpondt, and
  Demuynck}]{desplanques2020ecapa}
\bibinfo{author}{B.~Desplanques}, \bibinfo{author}{J.~Thienpondt},
  \bibinfo{author}{K.~Demuynck},
\newblock \bibinfo{title}{{ECAPA-TDNN}: Emphasized channel attention,
  propagation and aggregation in {TDNN} based speaker verification},
\newblock in: \bibinfo{booktitle}{Proc. Interspeech 2020},
  \bibinfo{publisher}{ISCA}, \bibinfo{year}{2020}, pp.
  \bibinfo{pages}{3830--3834}. \DOIprefix\doi{10.21437/Interspeech.2020-2650}.
\bibitem[{{SpeechBrain}(nd)}]{speechbrain2021ecapavoxceleb}
\bibinfo{author}{{SpeechBrain}}, \bibinfo{title}{spkrec-ecapa-voxceleb: Speaker
  verification with {ECAPA-TDNN} embeddings on {VoxCeleb} (model card)},
  \bibinfo{howpublished}{Hugging Face model repository}, \bibinfo{year}{n.d.}
  \URLprefix \url{https://huggingface.co/speechbrain/spkrec-ecapa-voxceleb}.
\bibitem[{Chen et~al.(2022)Chen, Wang, Chen, Wu, Liu, Chen, Li, Kanda,
  Yoshioka, Xiao, Wu, Zhou, Ren, Qian, Qian, Wu, Zeng, Yu, and
  Wei}]{chen2022wavlm}
\bibinfo{author}{S.~Chen}, \bibinfo{author}{C.~Wang},
  \bibinfo{author}{Z.~Chen}, \bibinfo{author}{Y.~Wu}, \bibinfo{author}{S.~Liu},
  \bibinfo{author}{Z.~Chen}, \bibinfo{author}{J.~Li},
  \bibinfo{author}{N.~Kanda}, \bibinfo{author}{T.~Yoshioka},
  \bibinfo{author}{X.~Xiao}, \bibinfo{author}{J.~Wu},
  \bibinfo{author}{L.~Zhou}, \bibinfo{author}{S.~Ren},
  \bibinfo{author}{Y.~Qian}, \bibinfo{author}{Y.~Qian},
  \bibinfo{author}{J.~Wu}, \bibinfo{author}{M.~Zeng}, \bibinfo{author}{X.~Yu},
  \bibinfo{author}{F.~Wei},
\newblock \bibinfo{title}{{WavLM}: Large-scale self-supervised pre-training for
  full stack speech processing},
\newblock \bibinfo{journal}{IEEE Journal of Selected Topics in Signal
  Processing} \bibinfo{volume}{16} (\bibinfo{year}{2022})
  \bibinfo{pages}{1505--1518}. \DOIprefix\doi{10.1109/JSTSP.2022.3188113}.
\bibitem[{{Microsoft}(2022)}]{microsoft2022wavlmsv}
\bibinfo{author}{{Microsoft}}, \bibinfo{title}{wavlm-base-plus-sv (model
  card)}, \bibinfo{howpublished}{Hugging Face model repository},
  \bibinfo{year}{2022}. \URLprefix
  \url{https://huggingface.co/microsoft/wavlm-base-plus-sv}.
\bibitem[{Pratap et~al.(2024)Pratap, Tjandra, Shi, Tomasello, Babu, Kundu,
  Elkahky, Ni, Vyas, Fazel-Zarandi, Baevski, Adi, Zhang, Hsu, Conneau, and
  Auli}]{pratap2024mms}
\bibinfo{author}{V.~Pratap}, \bibinfo{author}{A.~Tjandra},
  \bibinfo{author}{B.~Shi}, \bibinfo{author}{P.~Tomasello},
  \bibinfo{author}{A.~Babu}, \bibinfo{author}{S.~Kundu},
  \bibinfo{author}{A.~Elkahky}, \bibinfo{author}{Z.~Ni},
  \bibinfo{author}{A.~Vyas}, \bibinfo{author}{M.~Fazel-Zarandi},
  \bibinfo{author}{A.~Baevski}, \bibinfo{author}{Y.~Adi},
  \bibinfo{author}{X.~Zhang}, \bibinfo{author}{W.-N. Hsu},
  \bibinfo{author}{A.~Conneau}, \bibinfo{author}{M.~Auli},
\newblock \bibinfo{title}{Scaling speech technology to 1,000+ languages},
\newblock \bibinfo{journal}{Journal of Machine Learning Research}
  \bibinfo{volume}{25} (\bibinfo{year}{2024}) \bibinfo{pages}{1--52}.
  \URLprefix \url{https://jmlr.org/papers/v25/23-1318.html}.
\bibitem[{Xu et~al.(2022)Xu, Baevski, and Auli}]{xu2022phoneme}
\bibinfo{author}{Q.~Xu}, \bibinfo{author}{A.~Baevski},
  \bibinfo{author}{M.~Auli},
\newblock \bibinfo{title}{Simple and effective zero-shot cross-lingual phoneme
  recognition},
\newblock in: \bibinfo{booktitle}{Proceedings of Interspeech 2022},
  \bibinfo{year}{2022}. \bibinfo{note}{ArXiv:2109.11680}.
\bibitem[{{OpenAI}(2024)}]{openai2024whisperturbo}
\bibinfo{author}{{OpenAI}}, \bibinfo{title}{whisper-large-v3-turbo (model
  card)}, \bibinfo{howpublished}{Hugging Face model repository},
  \bibinfo{year}{2024}. \URLprefix
  \url{https://huggingface.co/openai/whisper-large-v3-turbo}.

\end{thebibliography}

\appendix
\section{Additional tables}\label{app:tables}

\Cref{tab:bakeoff_full} gives the bake-off with intervals for every metric, and \cref{tab:watermark} the watermark
test condition by condition.

\begin{table}[H]
\centering\small
\caption{Full bake-off on the Egyptian main set (32 texts, 96 utterances per system; digits: 8 texts, 24 utterances),
one seed, means with two-way bootstrap 95\% intervals over texts and voices. CER on digit sentences is the best of the
spelled-out Egyptian and the digit reference.}
\label{tab:bakeoff_full}
\begin{adjustbox}{max width=\linewidth}
\rawinput{generated/tab_bakeoff_full.tex}
\end{adjustbox}
\end{table}

\begin{table}[H]
\centering\small
\caption{Watermark detection after processing: \R{wm:att:nwm} held-out \BA outputs (detected: AudioSeal probability
$\geq 0.5$; all 16 bits: the fixed message decoded without error) and false positives on \R{wm:att:nclean}
unwatermarked clips passed through the same processing.}
\label{tab:watermark}
\begin{adjustbox}{max width=\linewidth}
\rawinput{generated/tab_watermark.tex}
\end{adjustbox}
\end{table}

\section{Listening test: design, analysis and deviations from the protocol}\label{app:listening}
The protocol (\texttt{BA/paper/human\_eval/listening\_test\_protocol.md}) was fixed before any rating was collected.

\paragraph{Design}
Four systems (\BA, \vox, \cbthree, NAMAA) and real speech, on held-out sentences never used for tuning. Each of 12
counterbalanced lists has two practice clips (not analysed), 24 generated clips on 24 different sentences (six per
system; sentence $k$ of list $l$ is spoken by system $(k+l) \bmod 4$, and the voice rotates with $l$), four real
colloquial clips from the calibration set as a hidden anchor, two repeats of generated clips, and four
speaker-similarity pairs (one per system, on sentences outside the list, against a second real clip of the cloned
speaker). Every clip is trimmed of leading and trailing silence and normalised to $-23$\,LUFS. For each clip the
listener rates how Egyptian it sounds (1, not Egyptian at all, to 5, a native Egyptian speaker) and how natural it is
(1, clearly machine, to 5, completely natural), and says whether a word was wrong, missing or garbled; for each pair,
whether the speaker is the same (1 to 5). Names are hidden and the order is random per listener.

\paragraph{Listeners and exclusions}
Adults who grew up in Egypt and speak Egyptian Arabic natively, recruited through the author's personal networks and unpaid; the
page asks for age band, gender, governorate and listening device, and no name. Of the sessions started,
\R{mlt:unfinished} were not finished and one was the author's own test of the page; both are excluded. The
quality checks of the protocol were made concrete for this design before any system score was computed: the
real-speech check passes when at least two of the four real clips are rated 4 or more on both scales, the consistency
check when at least one of the two repeats is rated within one point of its first rating on both scales, and a
listener failing both is excluded (\R{mlt:excl} of \R{mlt:complete}). The \R{mlt:n} remaining listeners come from
\R{mlt:govs} governorates and completed \R{mlt:lists} of the 12 lists.

\paragraph{Analysis}
As pre-specified: cumulative-link mixed models (logit link, R package \texttt{ordinal}) of each rating on the system
with random intercepts for listener, voice and sentence; the contrasts \BA $-$ \vox, \BA $-$ \cbthree and \vox $-$
\cbthree on both scales, Holm-corrected over the six; mean scores with two-way (listener and sentence) bootstrap
intervals; Krippendorff's $\alpha$ with the ordinal metric; and the rank correlation of the per-system Egyptian rating
with both classifiers and with CER. Each listener contributes the ratings of the 24 generated clips of the list; the
practice clips and the two repeats (used only for the consistency check) are not analysed. Script:
\texttt{BA/eval/scripts/listening\_analysis.py}; aggregate results: \texttt{BA/eval/results/listening\_multi.json}.
Added after the test and not in the protocol: the clip-level correlation of \cref{sec:dissociation}, between the mean
rating of each generated clip and its CER and classifier probabilities, with intervals from the same two-way bootstrap
(the per-clip means recomputed in each resample) and, for the within-system values, every measure and rating centred
on its system mean (\texttt{BA/eval/scripts/listening\_clip\_level.py}, \texttt{BA/eval/results/listening\_clips.json}). Individual answers and the audio stay private, as the consent text
promises.

\paragraph{Deviations from the protocol}
(i) The cloned voices are the six FLEURS speakers of the held-out set (three women, three men), so the listeners
rated the clips on which the
automatic measures of \cref{sec:dissociation,sec:results} were computed; the protocol planned recordings of six to ten
consenting volunteers, which were not collected. (ii) The design above replaces the protocol's sketch of about 60 clips
(four repeats, two real clips) with 36 ratings per listener, to keep a session near 12 minutes. (iii) The protocol asked
for headphones; the page also accepted earbuds and loudspeakers, and the results by device are reported in
\cref{sec:dissociation}. (iv) Listening stopped at 20 complete sessions of listeners not involved in the project, the
upper end of the planned 12--20; lists were assigned in turn to every session started, so the lists of unfinished
sessions stayed empty.

\section{Claim-to-results map}\label{app:claims}

Every number in the paper is produced by \path{BA/paper/scripts/make_assets.py} from the files below, each of which
records the command that produced it; the script and the files are in the archive (\zenodo).

\begin{center}\small
\begin{tabular}{@{}ll@{}}
\toprule
Section & Results files (\texttt{BA/eval/results/}) \\
\midrule
\Cref{sec:protocol} (calibration) & \texttt{bakeoff.json}, \texttt{dialect\_classifier2.json} \\
\Cref{sec:dissociation} & \texttt{bakeoff.json}, \texttt{bakeoff\_utterances.csv}, \texttt{dialect\_classifier2.json}, \\
 & \texttt{selection.json}, \texttt{uncertainty.json}, \texttt{listening\_test.json}, \\
 & \texttt{listening\_multi.json}, \texttt{listening\_clips.json}, \texttt{dialect\_features.json} \\
\Cref{sec:engine} & \texttt{codeswitch\_policy.json}, \texttt{asr\_check.json}, \texttt{chunk\_length.json}, \\
 & \texttt{reference\_thresholds.json}, \texttt{engine.json} \\
\Cref{sec:results} & \texttt{uncertainty.json}, \texttt{ablations.json}, \texttt{engine.json}, \texttt{long\_form.json}, \\
 & \texttt{long\_form\_windows.json}, \texttt{bench.json} \\
\Cref{sec:release} & \texttt{watermark.json}, \texttt{watermark\_attacks.json} \\
\bottomrule
\end{tabular}
\end{center}

\end{document}